\documentclass[12pt,a4paper]{article}

\usepackage{amsmath,amssymb,slashed,cancel}
\usepackage{cite,tabularx}
\usepackage{subcaption}
\usepackage{graphicx,color}
\usepackage[normalem]{ulem}
\usepackage{mathtools}
\usepackage{enumerate}
\usepackage{multirow}
\usepackage{bm}
\usepackage{braket}
\usepackage{xcolor}
\usepackage{tikz}

\usepackage{url}
\usepackage{comment}

\allowdisplaybreaks

\usepackage[height=8.85in,width=6.4in]{geometry}

\newcommand\package[2][\relax]{\texttt{#2\ifx#1\relax\relax\relax\else~\linebreak[0]#1\fi}}

\newcommand{\dd}{{\mathrm d}}
\newcommand{\DD}{{\mathrm D}}
\newcommand{\PP}{{\mathrm P}}
\newcommand{\Tr}{\operatorname{Tr}}

\newcommand{\calY}{\mathcal{Y}}
\newcommand{\calH}{\mathcal{H}}

\newcommand{\Omy}{\Omega^{(y)}}
\newcommand{\Omx}{\Omega^{(x)}}

\numberwithin{equation}{section} 
\def\beq#1\eeq{\begin{align}#1\end{align}}

\definecolor{BlueViolet}{rgb}{0.2, 0.00, 0.7}
\definecolor{Blue}{rgb}{0.15, 0.00, 0.9}
\usepackage[colorlinks=true,linkcolor=Blue,citecolor=Blue,urlcolor=BlueViolet]{hyperref}

\begin{document}

\begin{titlepage}
\begin{flushright}
YITP-26-179
\end{flushright}
\begin{center}
\title{

}
{\Large\bfseries
Hodge-like decomposition of gauge fields
and harmonic-mode condensation on $M^4 \times S^2$
\par}
\vspace{0.6cm}
{\large
Kento Asai$^{a}$,\quad
Yuki Honda$^{b}$,\quad
Joe Sato$^{b}$,\\[1mm]
Kotaro Tanaka$^{b}$,\quad
Yujiro Tsuchiya$^{b}$
\par}
\vspace{0.4cm}
{\small\itshape
$^{a}$Yukawa Institute for Theoretical Physics, Kyoto University,
Kyoto 606--8502, Japan\\[1mm]
$^{b}$Department of Physics, Faculty of Engineering Science,
Yokohama National University,\\
Yokohama, Kanagawa 240--8501, Japan
\par}
\vspace{0.5cm}
{\bfseries Abstract\par}
\end{center}
\vspace{-0.3cm}
{\small
\leftskip=1.2em \rightskip=1.2em
\noindent
We study pure Yang--Mills theory with a general gauge group on a six-dimensional spacetime, $M^4\times S^2$, in the presence of a nontrivial background, $\braket{A_\varphi} =\bm{\mu}\cdot\bm{H}\cos\theta$. Since the covariant exterior derivative associated with this background is not nilpotent, a naive extension of the conventional Hodge decomposition of the extra-dimensional gauge components is not orthogonal. We therefore construct an orthogonal, background-gauge-covariant Hodge-like decomposition. The extra-dimensional gauge fields are decomposed into an exact-like mode (Nambu--Goldstone mode), a coexact-like mode (physical scalar), and a harmonic-like mode. Performing the Kaluza--Klein (KK) mode expansion with a suitable gauge-fixing term, we diagonalize the quadratic action so that the physical scalar, the Nambu--Goldstone mode, and the harmonic-like scalar modes have no mixing with each other, and derive their KK mass spectra. We show that the harmonic-like modes are tachyonic and indicate an instability of the background. In particular, some of the harmonic-like modes correspond to the solution of the coset space dimensional reduction (CSDR) method. We identify tachyonic degrees of freedom that have not been considered in previous studies based on the CSDR method. To investigate the condensation, we evaluate the potential of the harmonic modes and work out examples in $SU(3)$.
We find that minima of the harmonic potential do not necessarily satisfy the full six-dimensional Yang--Mills equations.

\par}
\end{titlepage}

\tableofcontents

\newpage

\section{Introduction}
\label{sec:introduction}

Despite the remarkable success of the Standard Model (SM),
fundamental questions remain regarding the structure of its
gauge symmetry and the origin of the Higgs field.
Grand unified theories (GUTs) provide a framework for
understanding the gauge structure of the
SM~\cite{Georgi:1974sy,Fritzsch:1974nn,Georgi:1974my,Georgi:1975qb}.
Higher-dimensional gauge theories offer various possibilities
for gauge symmetry breaking as well as for the unification
of gauge and scalar fields.
In particular, the extra-dimensional components of gauge fields
behave as scalar fields in four dimensions.
This feature has been extensively studied in the context of
gauge-Higgs unification
(GHU)~\cite{Manton:1979kb,Fairlie:1979at,Fairlie:1979zy,
Hatanaka:1998yp,Antoniadis:2001cv,Burdman:2002se,Hasegawa:2015vqa}
and grand gauge-Higgs unification~\cite{Lim:2007jv,Kojima:2011ad,
Hosotani:2015hoa,Yamatsu:2015oit,Furui:2016owe,Hosotani:2017edv,
Maru:2019lit,Angelescu:2021nbp,Maru:2024ljf,Komori:2025wji}.
Various mechanisms of gauge symmetry breaking in higher-dimensional
theories have been investigated, including coset space dimensional
reduction (CSDR)~\cite{Forgacs:1979zs,Bais:1985yd, Kozimirov:1988csdr, Kapetanakis:1992hf, Jittoh:2008jc,Jittoh:2008bs,Jittoh:2009th,Dolan:2009ie,Asai:2023wxw},
nonintegrable phases~\cite{Hosotani:1983xw,Davies:1987ei,Hosotani:1988bm,
Davies:1988wt}, and orbifold boundary
conditions~\cite{Kawamura:1999nj, Kubo:2001zc,Haba:2002py,Haba:2004qf}.

Among various compact extra-dimensional spaces, a two-dimensional
sphere $S^2$ and its
orbifolds have been considered in various
contexts~\cite{Manton:1979kb,Lim:2006bx,Nomura:2008sx,Maru:2009wu, Maru:2009cu,
Chiang:2010hy,Chiang:2011sj,Dohi:2014fqa, Maru:2014cba}.
A remarkable feature of gauge theories on $S^2$ is that they
admit nontrivial classical solutions of the Yang--Mills equations,
which can be introduced as background gauge fields and lead to
gauge symmetry breaking~\cite{Wu:1975es, Manton:1979kb,Atiyah:1982fa}.
Such magnetic backgrounds have also been studied in the context
of flux compactifications~\cite{Horvath:1977st,Salam:1981xd,
Randjbar-Daemi:1982bjy,Randjbar-Daemi:1982opc,Salam:1984cj}.
In the presence of a nontrivial background, the extra-dimensional
components of the gauge fields can give rise to scalar fields
with negative mass squared~\cite{Nielsen:1978rm, Brandt:1979kk,Coleman:1982cx, Atiyah:1982fa, Randjbar-Daemi:1983zma, Schellekens:1984stability,  Horvathy:1988monopole, Dvali:2001qr,
Burgess:2008yx,Zhang:2011dr}.
The mode functions of charged vector fields in monopole
backgrounds have been studied in
Refs.~\cite{Olsen:1990jm,Weinberg:1993sg}.
Their condensation can lead to further gauge symmetry breaking
or symmetry restoration~\cite{Manton:1979kb, Burgess:2008yx, Iso:2021nas}.
It is therefore important to understand the scalar degrees
of freedom and their potentials in the presence of
such backgrounds.

In our previous study~\cite{Asai:2025hdf}, we investigated
pure Yang--Mills theory with a general gauge group on
$M^4\times S^2$ in the presence of a nontrivial background gauge
field and, performing the Kaluza--Klein (KK) expansion~\cite{Kaluza:1921tu,Klein:1926tv},
derived the mass spectrum of the four-dimensional gauge fields.
We also expanded the extra-dimensional gauge components
in terms of two scalar fields.
In the present paper, we extend this analysis to investigate
the scalar sector in more detail.
Taking into account the non-nilpotency of the background-covariant
exterior derivative, we construct an orthogonal,
background-gauge-covariant Hodge-like decomposition
following Ref.~\cite{Kupferman:2025}.
This decomposition separates the extra-dimensional gauge field
into exact-like, coexact-like, and harmonic-like sectors.
With a suitable gauge-fixing term, we diagonalize the quadratic
action and derive the KK mass spectra of these sectors.

In particular, the harmonic modes have negative mass squared and indicate an instability of the background.
The harmonic sector coincides with
the exceptional monopole vector harmonics of Refs.~\cite{Olsen:1990jm, Weinberg:1993sg}, giving rise to the tachyonic
modes found in Ref.~\cite{Randjbar-Daemi:1983zma}. Our decomposition incorporates these modes into an orthogonal
parametrization of the internal gauge field and enables a systematic derivation of their
multi-mode potential beyond the CSDR sector.

While the harmonic modes independent of the extra-dimensional coordinates correspond to the scalar modes considered by Manton~\cite{Manton:1979kb},
our decomposition also identifies tachyonic degrees of freedom with nontrivial dependence on the extra-dimensional coordinates.
To investigate their condensation, we derive a general expression for the potential of the harmonic modes and apply it to two examples in $SU(3)$ gauge theory.
We examine the minima of the harmonic potential and their consistency with the full six-dimensional Yang--Mills equations.

This paper is organized as follows.
In Sec.~\ref{sec:YM}, we introduce pure Yang--Mills theory on $M^4\times S^2$ with a background gauge field.
In Sec.~\ref{sec:hodge-likedecomposition}, we construct the Hodge-like decomposition and perform the KK mode expansion.
The KK mass spectra and the potential of the harmonic modes are derived in Secs.~\ref{sec:spectrum} and \ref{sec:potential}, respectively.
In Sec.~\ref{sec:application}, we apply our framework to $SU(3)$ gauge theory and investigate harmonic-mode condensation.
Finally, Sec.~\ref{sec:summary} is devoted to summary and discussion.

\section{Pure Yang--Mills theory on \texorpdfstring{$M^4 \times S^2$}{M4 x S2} spacetime}
\label{sec:YM}
We consider a six-dimensional spacetime $M^4\times S^2$, which consists of a four-dimensional Minkowski spacetime $M^4$ and a compact two-dimensional sphere $S^2$. We denote the coordinates by $X^M=(x^\mu,y^a)$, where $\mu=0,1,2,3$ and $(y^5,y^6)=(\theta,\varphi)$. The metric is given by
\begin{align}
 G_{MN}=\begin{pmatrix}\eta_{\mu\nu}&0\\0&g_{ab}\end{pmatrix},
\end{align}
where $\eta_{\mu\nu}=\mathrm{diag}(1,-1,-1,-1)$ and $g_{ab}=\mathrm{diag}(-R^2,-R^2\sin^2\theta)$, with $R$ being the radius of $S^2$. Hereafter, we set $R=1$ in the calculations and restore it in the mass spectrum and the scalar potential.

We express the gauge field as a Lie-algebra-valued one-form,
\begin{align}
 A&=A_M\dd X^M=A^{(x)}+A^{(y)},\nonumber\\
 A^{(x)}&=A_\mu\dd x^\mu,~~A^{(y)}=A_a\dd y^a.
\end{align}
The field strength and the Yang--Mills action are given by
\begin{align}
 F&=\dd A-igA\wedge A=\frac12 F_{MN}\dd X^M\wedge\dd X^N,\\
 S_{\mathrm{YM}}&=-\int_{M^4\times S^2}\Tr(F\wedge\star F)\nonumber\\
 &=-\frac12\int_{M^4\times S^2}\Omega~\Tr(F_{MN}F^{MN}),
 \label{eq:YMaction}
\end{align}
where $g$ is the six-dimensional gauge coupling constant, $\star$ denotes the six-dimensional Hodge star, and $\Omega=\Omx\wedge\Omy$, with $\Omx=\dd x^0\wedge \dd x^1 \wedge \dd x^2\wedge \dd x^3$ and $\Omy=R^2\sin\theta~\dd\theta\wedge\dd\varphi$. It is useful to separate the exterior derivative into $\dd=\dd^{(x)}+\dd^{(y)}$. For a $p$-form $\omega^{(x)}$ on $M^4$ and a $q$-form $\eta^{(y)}$ on $S^2$, the Hodge star satisfies
\begin{align}
 \star(\omega^{(x)}\wedge\eta^{(y)})=
 (-1)^{q(4-p)}(\star^{(x)}\omega^{(x)})\wedge
 (\star^{(y)}\eta^{(y)}),
 \label{eq:starproduct}
\end{align}
where $\star^{(x)}$ and $\star^{(y)}$ denote the Hodge star on $M^4$ and $S^2$, respectively.
We note that we use the Hodge star associated with the metric. In particular on $S^2$, at $R=1$, $\star^{(y)}\dd\theta=-\sin\theta~\dd\varphi$ and $\star^{(y)}\dd\varphi=(\sin\theta)^{-1}\dd\theta$. The details are summarized in Appendix \ref{app:hodge-star}.

As in Ref.~\cite{Asai:2025hdf}, we introduce a nontrivial classical solution of the Yang--Mills equation as the background gauge field,
\begin{align}
 \bar A=\mu\cos\theta~\dd\varphi,
 \qquad \mu=\bm\mu\cdot\bm H,
 \label{eq:background}
\end{align}
where $\bm H$ are the Cartan generators. The background field strength is
\begin{align}
 \bar F\equiv \dd \bar{A} -ig \bar{A} \wedge \bar{A}  = -\mu\sin\theta~\dd\theta\wedge\dd\varphi
 =-\mu\Omy.
\end{align}
Hereafter, we denote the fluctuations around this background by $A$, so that the full gauge field is $\bar A+A$. Accordingly, the field strength is rewritten as
\begin{align}
 F&=\bar F+\DD A-igA\wedge A,
\label{eq:F-expanded}
\end{align}
where we define the covariant exterior derivative $\DD$ for an adjoint-valued $n$-form $\omega$ as
\begin{align}
     \DD\omega=\dd\omega-ig\{\bar A\wedge\omega-(-1)^n\omega\wedge\bar A\}.
     \label{eq:definition-D}
\end{align}
Since $\mu$ is independent of the coordinates and commutes with $\bar A$, we
have $\DD\star\bar F=0$, and the configuration in Eq.~\eqref{eq:background} satisfies
the Yang--Mills equation~\cite{Atiyah:1982fa}.
Because the background lies only in the extra dimensions, $\DD=\dd^{(x)}+\DD^{(y)}$. Its components act on the Lie-algebra-valued coefficients as
\begin{align}
 D_\theta=\partial_\theta,\qquad D_\varphi=\partial_\varphi-ig\cos\theta~\hat\mu,
 \label{eq:Dcomponents}
\end{align}
where $\hat\mu\bullet\equiv[\mu,\bullet]$.

We use the Cartan--Weyl basis,
\begin{align}
 A_M=\sum_i A_M^i H_i+\sum_{\alpha} A_M^\alpha E_\alpha,
\end{align}
where $i$ runs over the Cartan generators and $\alpha$ runs over all roots, with
$[H_i,E_\alpha]=\alpha_iE_\alpha$, $[E_\alpha,E_{-\alpha}]=\bm\alpha\cdot\bm H$,
and $(A_M^i )^* = A_M^i$, $(A_M^\alpha)^*=A_M^{-\alpha}$. We choose the normalization
\begin{align}
 &\Tr(H_iH_j)=\tfrac12\delta_{ij},\qquad
 \Tr(E_{-\beta}E_\alpha)=\tfrac12\delta_{\alpha\beta},\nonumber\\
 &\Tr(H_iE_\alpha)=0,\qquad E_\alpha^\dagger=E_{-\alpha}.
 \label{eq:tracenorm}
\end{align}
The action of the background field on each generator is diagonal,
\begin{align}
 g\hat\mu H_i=0,\qquad g\hat\mu E_\alpha=k_\alpha E_\alpha,
 \quad k_\alpha\equiv g\bm\alpha\cdot\bm\mu.
 \label{eq:charge}
\end{align}
Thus, $k_\alpha$ is interpreted as the charge of the $\alpha$-direction with respect to the background. In this work, we consider initial backgrounds for which all the charges $k_\alpha$ are integers, and use the regular mode functions with vanishing surface terms as in Ref.~\cite{Asai:2025hdf}. We also use $k$ to denote the charge of the Cartan components, for which $k=0$.

From Eq.~\eqref{eq:F-expanded}, we obtain the actions as follows:
\begin{align}
    S_{\text{YM}}\big|_{\text{const}} =&  -\int \Tr\Big[\bar{F} \wedge \star \bar{F}\Big]= -\int \Omega \Tr(\mu^2),
    \label{eq:SYM-const}
    \\
    S_{\text{YM}}\big|_{\text{linear}} =&  -\int \Tr\Big[2(\DD A) \wedge \star \bar{F}    
    \Big]=0,
    \label{eq:SYM-linear}
    \\
    S_{\text{YM}}\big|_{\text{quad}} =&  -\int \Tr\Big[- 2ig (A^{(y)} \wedge A^{(y)}) \wedge \star \bar{F}
    +(\DD A)\wedge \star (\DD A)
    \Big],
    \label{eq:SYM-quad}
    \\
     S_{\text{YM}}\big|_{\text{cubic}} =& -\int \Tr\Big[ -2ig (\DD A )
    \wedge \star (A \wedge A)
    \Big],
    \label{eq:SYM-cubic}
    \\
     S_{\text{YM}}\big|_{\text{quar}} =& -\int \Tr\Big[-g^2 (A \wedge A)
    \wedge \star (A \wedge A) \Big],
    \label{eq:SYM-quar}
\end{align}
where we used the hermiticity of the gauge field. The linear term vanishes because the background satisfies the Yang--Mills equation.

\section{Hodge-like decomposition of gauge fields}
\label{sec:hodge-likedecomposition}

\subsection{Decomposition of extra-dimensional components}
\label{sec:decomposition}
In four dimensions, the extra-dimensional components $A^{(y)}$ behave as scalar fields. In the absence of the background field, they can be decomposed by the ordinary Hodge decomposition on $S^2$. In the presence of the background field, however, the covariant exterior derivative does not satisfy nilpotency.
On $S^2$, we denote
by $\DD_p^{(y)}$ the operator $\DD^{(y)}$ acting on adjoint-valued $p$-forms
($p=0,1$), so that numeral subscripts specify form degrees and $D_\theta$ and
$D_\varphi$ in Eq.~\eqref{eq:Dcomponents} denote coordinate components.
In
the following discussion on $S^2$, we omit the superscript $(y)$ for simplicity.
For adjoint-valued $p$-forms $u$ and $v$ on $S^2$, we define the inner product
\begin{align}
 (u,v)_p\equiv\int_{S^2}\Tr\big(u^\dagger\wedge\star^{(y)}v\big),
 \label{eq:innerproduct}
\end{align}
and define the formal adjoint $\DD_p^\dagger$, mapping $(p+1)$-forms to
$p$-forms, by $(\DD_pu,v')_{p+1}=(u,\DD_p^\dagger v')_p$. As shown in
Appendix~\ref{app:hodge-star}, $\DD_p^\dagger=-\star^{(y)}\DD_{1-p}\star^{(y)}$. For
an adjoint-valued zero-form $\phi$, we find
\begin{align}
\DD^{2} \phi = \DD_1\DD_0\phi=-ig[\bar F,\phi]
 =ig\hat\mu\phi~\Omy.
 \label{eq:nonnilpotency}
\end{align}
Since $\DD_1\DD_0\ne0$ on charged components, the images of $\DD_0$ and $\DD_1^\dagger$ are not orthogonal in general, and the ordinary Hodge decomposition cannot be applied
directly.

In Eq.~\eqref{eq:nonnilpotency}, the derivative terms cancel and $\DD_1\DD_0$ reduces to a zeroth-order algebraic operator. Then, following Ref.~\cite{Kupferman:2025}, we introduce the corrected covariant exterior derivatives
\begin{align}
 \widetilde{\DD}_0=\DD_0,\qquad
 \widetilde{\DD}_1=\DD_1(1-\PP),
 \label{eq:correctedD}
\end{align}
where $\PP$ is the projection defined as follows:
\begin{align}
 \PP=\DD_0\Delta_0^+\DD_0^\dagger,\qquad
 \Delta_0=\DD_0^\dagger\DD_0.
 \label{eq:projector}
\end{align}
Here, $\Delta_0^+$ denotes the inverse of $\Delta_0$ on its nonzero eigenspaces and is defined to be zero on its kernel. For the nonzero modes of $\Delta_0$, we obtain $\PP\DD_0=\DD_0$ from $\Delta_0^+\Delta_0=1$.
For the zero modes, the same relation holds since
$\ker\Delta_0=\ker\DD_0$.
Therefore, the corrected derivatives satisfy
\begin{align}
    \widetilde{\DD}_1\widetilde{\DD}_0=0,\qquad
    \widetilde{\DD}_0^\dagger\widetilde{\DD}_1^\dagger=0.
\end{align}

It follows that $A^{(y)}$ can be decomposed as
\begin{align}
 A^{(y)}=\widetilde{\DD}_1^\dagger\Phi+\widetilde{\DD}_0\chi+h,
 \label{eq:hodgedecomposition}
\end{align}
where $\Phi$ is a two-form, $\chi$ is a zero-form, and $h$ is a harmonic one-form on $S^2$, satisfying
\begin{align}
 \widetilde{\DD}_1h=0,\qquad
 \widetilde{\DD}_0^\dagger h=0.
 \label{eq:harmonicconditions}
\end{align}
The three terms in Eq.~\eqref{eq:hodgedecomposition} are mutually orthogonal with respect to the integrated inner product in Eq.~\eqref{eq:innerproduct}. The completeness of the decomposition follows from the results in Ref.~\cite{Kupferman:2025}.
In the Hodge-like decomposition, these three
summands define the coexact-like, exact-like, and harmonic-like sectors.
To express $\Phi$ as a scalar field, we define $\phi=\star^{(y)}\Phi$, i.e., $\Phi=\phi\Omy$. Using Eqs.~\eqref{eq:nonnilpotency} and \eqref{eq:correctedD}, we obtain
\begin{align}
 \widetilde{\DD}_1^\dagger\Phi
 &= (1-\PP)\DD_1^\dagger\Phi\nonumber\\
 &=-\star^{(y)}\DD_0\phi+\DD_0\Delta_0^+ig\hat\mu\phi.
 \label{eq:coexact}
\end{align}
We define the angular operator on zero-forms by
\begin{align}
 \hat{\bm J}^{2}=-\Delta_0
 =-\frac{1}{\sin\theta}\partial_\theta(\sin\theta\partial_\theta)
 -\frac{1}{\sin^2\theta}D_\varphi^2.
 \label{eq:Jhat}
\end{align}
The minus sign in $\Delta_0=-\hat{\bm J}^{2}$ follows from our negative-definite extra-dimensional metric. 
With this definition, we have
\begin{align}
 \DD_1\widetilde{\DD}_1^\dagger\Phi
 =-\Big[\hat{\bm J}^{2}\phi
 -g^2\hat\mu(\hat{\bm J}^{2})^+\hat\mu\phi\Big]\Omy.
 \label{eq:coexactcurvature}
\end{align}
Here, $(\hat{\bm J}^2)^+\equiv-\Delta_0^+$ denotes the inverse of $\hat{\bm J}^2$ on its nonzero eigenspaces and vanishes on its
kernel.
In components, Eq.~\eqref{eq:hodgedecomposition} reads
\begin{align}
 A_\theta=&~-\frac{1}{\sin\theta}D_\varphi\phi+\partial_\theta\chi
 +h_\theta-ig\partial_\theta(\hat{\bm J}^{2})^+\hat\mu\phi,\\
 A_\varphi=&~\sin\theta~\partial_\theta\phi+D_\varphi\chi
 +h_\varphi-igD_\varphi(\hat{\bm J}^{2})^+\hat\mu\phi.
 \label{eq:componentdecomp}
\end{align}
Building on the decomposition in Ref.~\cite{Asai:2025hdf},  the two additional ingredients are the correction involving $(\hat{\bm J}^{2})^+$ and the harmonic one-form $h$. The former ensures the orthogonality between the $\phi$ and $\chi$ sectors, whereas the latter describes the complementary 
harmonic sector. In Sec.~\ref{sec:spectrum}, we identify $\phi$ and $\chi$ as a physical scalar field and a Nambu--Goldstone (NG) mode, respectively.

\subsection{Quadratic terms and gauge fixing}
In the quadratic terms, Eq.~\eqref{eq:SYM-quad}, the terms mixing $A^{(x)}$ and $A^{(y)}$ arise from the inner product of $\dd^{(x)}A^{(y)}$ and $\DD^{(y)}A^{(x)}$. To eliminate these terms, we introduce a zero-form gauge-fixing function and the corresponding action,
\begin{align}
 \widetilde G(A)&\equiv \dd^{(x)\dagger}A^{(x)}
 +\xi\widetilde{\DD}_0^{(y)\dagger}A^{(y)},\\
 S_{\mathrm{gf}}&\equiv-\frac{1}{\xi}\int~\Tr[\widetilde G(A)\wedge \star \widetilde{G}(A)] 
 =-\frac{1}{\xi}\int\Omega~\Tr[\widetilde G(A)^2],
\end{align}
where $\xi$ is the gauge-fixing parameter and $\dd^{(x)\dagger}A^{(x)}=-\partial_\mu A^\mu$.
After partial integration, the mixed term of $A^{(x)}$ and $A^{(y)}$ in $ S_{\text{YM}}|_{\text{quad}}$ is canceled by the corresponding term in $S_{\mathrm{gf}}$. We note that the Hodge-like decomposition gives
\begin{align}
 \widetilde{\DD}_0^{(y)\dagger}A^{(y)}
 =\DD_0^{(y)\dagger}\DD_0^{(y)}\chi
 =-\hat{\bm J}^{2}\chi.
\end{align}
The gauge-fixing term involves only $\chi$ among the four-dimensional scalar fields, $\phi, \chi$ and $h$. 

Using the orthogonality of the three sectors in Eq.~\eqref{eq:hodgedecomposition}, the relations given in Sec.~\ref{sec:decomposition}, and the identities summarized in Appendix~\ref{app:hodge-star}, we obtain the quadratic action
\begin{align}
S^{(2)}= S_{\mathrm{YM}}\big|_{\text{quad}}+S_{\mathrm{gf}}=\int\Omega~\Tr\Big[&
 A^\mu(\Box+\hat{\bm J}^{2})A_\mu
 +\left(\frac1\xi-1\right)A^\mu\partial_\mu\partial^\nu A_\nu\nonumber\\
 &-\phi\Box\left(\hat{\bm J}^{2}-g^2\hat\mu(\hat{\bm J}^{2})^+\hat\mu\right)\phi
 -(\hat{\bm J}^{2}\phi)^2+g^2\phi\hat\mu^2\phi\nonumber\\
 &-\chi\Box\hat{\bm J}^{2}\chi-\xi(\hat{\bm J}^{2}\chi)^2
 +h^a\Box h_a+\frac{2ig}{\sin\theta}h_\theta(\hat\mu h_\varphi)\Big],
 \label{eq:SYM-quad-expanded}
\end{align}
where $\Box=\partial_\mu\partial^\mu$ and $h^a=g^{ab}h_b$. As in Ref.~\cite{Asai:2025hdf}, the gauge-fixing function cancels the mixing between the four-dimensional and extra-dimensional components of the gauge field.
In the present decomposition, the correction term in Eq.~\eqref{eq:coexact} ensures the orthogonality between the $\phi$ and $\chi$ sectors. 
Thus, there are no mixing terms among $\phi$, $\chi$, and $h$ in the quadratic action.
The vector spectrum agrees with that obtained in Ref.~\cite{Asai:2025hdf}, while the harmonic modes $h$ form an additional scalar sector.

\subsection{Mode expansion of \texorpdfstring{$A_\mu$, $\phi$, and $\chi$}{A\_mu, phi, and chi}}
\label{sec:regular}
To perform the KK expansion, we first consider the eigenfunctions of the operator $\hat{\bm J}^{2}$. For each component of charge $k$, it reduces to
\begin{align}
 \bm J^{(k)2}={}&-\frac{1}{\sin\theta}\partial_\theta(\sin\theta\partial_\theta)
 -\frac{1}{\sin^2\theta}\partial_\varphi^2
 +2ik\frac{\cos\theta}{\sin^2\theta}\partial_\varphi
 +k^2\frac{\cos^2\theta}{\sin^2\theta}.
 \label{eq:Jk}
\end{align}
As in Refs.~\cite{Wu:1976ge,Asai:2025hdf}, its eigenfunctions are denoted by $\calY_{kjm}(\theta,\varphi)$ and satisfy
\begin{align}
 \bm J^{(k)2}\calY_{kjm}&=\lambda_{kj}\calY_{kjm},\\
 \lambda_{kj}&\equiv j(j+1)-k^2,\label{eq:lambda}\\
 j&=|k|,|k|+1,\ldots,\qquad m=-j,\ldots,j.
\end{align}
The eigenfunctions are normalized as
\begin{align}
 \int \dd\theta \dd\varphi~\sin\theta~
 \calY_{kjm}^*\calY_{kj'm'}=\delta_{jj'}\delta_{mm'}.
\end{align}
Following the standard phase convention, we choose phases such that $\mathcal{Y}_{kjm}^*=(-1)^{m+k}\mathcal{Y}_{-k,j,-m}$, so hermiticity of real fields implies $(X^i_{jm})^*=(-1)^{m}X^i_{j,-m}$ and $(X^\alpha_{jm})^*=(-1)^{m+k_\alpha}X^{-\alpha}_{j,-m}$ for $X=A_\mu,\phi,\chi$. For $k=0$, the eigenfunctions reduce to the ordinary spherical harmonics $Y_{jm}$, with the corresponding phase convention. The explicit forms of the eigenfunctions and their normalization factors are given in Appendix~\ref{app:scalar-mode-functions}.

Let $b$ denote a Cartan or root component $i, \alpha$ of charge $k$. The KK expansion of $A_\mu^b$ is given by
\begin{align}
 A_\mu^b(x,\theta,\varphi)=
 \sum_{j=|k|}^\infty\sum_{m=-j}^j A^b_{\mu,jm}(x)\calY_{kjm}.
 \label{eq:Amodes}
\end{align}
The KK expansion of $\chi^b$ is given by 
\begin{align}
 \chi^b(x,\theta,\varphi)=
 \left\{
 \begin{aligned}
     \sum_{j = |k|}^\infty \sum_{m=-j}^j
 \frac{1}{\sqrt{\lambda_{kj}}}\chi^b_{jm}(x)\calY_{kjm}     \quad &(|k| \geq 1)
    \\
    \sum_{j= 1}^\infty \sum_{m=-j}^j
 \frac{1}{\sqrt{\lambda_{kj}}}\chi^b_{jm}(x)\calY_{kjm}
    \quad &(|k| = 0)
 \end{aligned}
 \right..
 \label{eq:chimodes}
\end{align}
The zero modes are removed from the Lagrangian, so that the expansion of $\chi$ contains only modes with $\lambda_{kj}>0$.
Next, let us consider the KK expansion of $\phi$.
Since the coefficient of the kinetic term for each eigenfunction of $\phi^b$ is proportional to
\begin{align}
\begin{cases}
     \lambda_{kj}-\dfrac{k^2}{\lambda_{kj}} &\quad (j\geq |k|+1)
     \\
     \lambda_{kj} = 0 &\quad (j = |k| = 0 )
     \\
     \lambda_{kj}-\dfrac{k^2}{\lambda_{kj}} =0 &\quad (j =  |k|\geq 1)
\end{cases},
 \label{eq:phinorm}
\end{align}
only the modes satisfying $j\geq |k|+1$ remain in the Lagrangian.
We therefore obtain the following expansion of $\phi^b$:
\begin{align}
 \phi^b(x,\theta,\varphi)=
 \sum_{j=|k|+1}^\infty\sum_{m=-j}^j
 \sqrt{\frac{\lambda_{kj}}{\lambda_{kj}^2-k^2}}
 \phi^b_{jm}(x)\calY_{kjm}.
 \label{eq:phimodes}
\end{align}
The other modes do not contribute to $A^{(y)}$ through $\phi$.

For $k=0$, the normalization factors in Eqs.~\eqref{eq:chimodes} and \eqref{eq:phimodes} are both $1/\sqrt{j(j+1)}$. These factors are chosen such that the four-dimensional kinetic terms are canonically normalized. The absence of the $j=|k|$ mode of $\phi$ is particularly important. 
The $j=|k|>0$ mode of $\phi$, which was retained in Ref.~\cite{Asai:2025hdf} as a possible scalar mode, is thus a redundant mode of the scalar parametrization.

\subsection{Mode expansion of harmonic one-forms}
\label{sec:harmonics}
We next consider the harmonic one-form $h$. Since $\widetilde{\DD}_0^\dagger=\DD_0^\dagger$, the condition $\widetilde{\DD}_0^\dagger h=0$ implies $\PP h=0$. Thus, Eq.~\eqref{eq:harmonicconditions} can be rewritten in terms of the original covariant derivatives,
\begin{align}
 \DD_1 h=0,\qquad \DD_0^\dagger h=0.
 \label{eq:Dhzero}
\end{align}
The same conditions characterize the exceptional vector monopole harmonics discussed in Ref.~\cite{Weinberg:1993sg}. In components, these conditions lead to
\begin{align}
 \partial_\theta h_\varphi-D_\varphi h_\theta&=0,\\
 \partial_\theta(\sin\theta~h_\theta)
 +\frac{1}{\sin\theta}D_\varphi h_\varphi&=0.
\end{align}
Introducing the orthonormal-frame components $h_{\hat\theta}=h_\theta$ and $h_{\hat\varphi}=h_\varphi/\sin\theta$, we define
\begin{align}
 h^\pm=\frac{1}{\sqrt2}(h_{\hat\theta}\pm ih_{\hat\varphi}).
 \label{eq:hpm}
\end{align}
Since the gauge field is Hermitian, $(h^+)^\dagger=h^-$. The equations for $h^\pm$ are decoupled as follows:
\begin{align}
 \partial_\theta(\sin\theta~h^\pm)\mp i\partial_\varphi h^\pm
 \mp g\cos\theta~\hat\mu h^\pm=0.
 \label{eq:hfirst}
\end{align}
We expand $h^+$ in the eigenbasis of $-i\partial_\varphi$ and $g\hat\mu$. For a root component proportional to $e^{im\varphi}E_\alpha$, its $\theta$-dependent part satisfies
\begin{align}
 \left[\partial_\theta\sin\theta+m-k_\alpha\cos\theta\right]
 h_{\alpha,m}^+(x,\theta)=0.
\end{align}
The solution is proportional to
\begin{align}
 h_{\alpha,m}^+(x,\theta)\propto
 h_{\alpha,m}(x)\left(\tan\frac{\theta}{2}\right)^{-m}
 (\sin\theta)^{k_\alpha-1}.
\end{align}
Near the poles $\theta=0$ and $\pi$, the $\theta$ dependence behaves as
$\theta^{k_\alpha-1-m}$ and $(\pi-\theta)^{k_\alpha-1+m}$, respectively. Requiring the modes to be regular, we obtain
\begin{align}
k_\alpha \geq 1, \qquad |m| \leq k_\alpha-1.
 \label{eq:hallowed}
\end{align}
In particular, no harmonic mode exists for a component of charge zero,  which
justifies expanding $h^+$ solely in root components. The KK expansions of $h^+$ and $h^-$ are therefore given by
\begin{align}
 h^+&=\sum_{\substack{\alpha\\\text{with}~ k_\alpha\geq1}}
 \sum_{m=-k_\alpha+1}^{k_\alpha-1}
 h_{\alpha,m}(x)\calH_{k_\alpha m}E_\alpha,\label{eq:hplus}\\
 h^-&=\sum_{\substack{\alpha\\\text{with} ~k_\alpha\geq1}}
 \sum_{m=-k_\alpha+1}^{k_\alpha-1}
 h_{\alpha,m}^*(x)\calH_{k_\alpha m}^*E_{-\alpha},\label{eq:hminus}
\end{align}
where the normalized harmonic mode function is
\begin{align}
 \calH_{km}(\theta,\varphi)&=\frac{C_{km}}{\sqrt{2\pi}}e^{im\varphi}
 \left(\tan\frac{\theta}{2}\right)^{-m}(\sin\theta)^{k-1},\label{eq:Hfunction}\\
 C_{km}&=\frac{(-1)^{k-1}}{\sqrt{2^{2k-1}B(k-m,k+m)}}.
 \label{eq:Hnorm}
\end{align}
Here, $B(a,b)=\Gamma(a)\Gamma(b)/\Gamma(a+b)$ is the beta function. The normalization follows from
\begin{align}
 \int \dd\theta \dd\varphi~\sin\theta~
 \calH_{km}^*\calH_{km'}=\delta_{mm'}.
\end{align}
There is an identity between $\calH_{km}$ and $\calY_{kjm}$ as follows.
\begin{align}
 \calH_{km}(\theta,\varphi)=\calY_{k-1,k-1,m}(\theta,\varphi),
 \qquad k\geq1,\quad |m|\leq k-1.
 \label{eq:H-Y-identity}
\end{align}
This relation is explicitly derived in Appendix~\ref{app:harmonic-mode-functions}.
Notice that the harmonic sector contains $2k_\alpha-1$ independent complex scalar fields for each root of positive integer charge $k_\alpha$. These correspond to the exceptional $j=k_\alpha-1$ multiplet of Ref.~\cite{Weinberg:1993sg}. 
In particular, for $k_\alpha=1$, there is only one mode
with $m=0$, whose mode function is independent of the
extra-dimensional coordinates:
$\calH_{10}=1/\sqrt{4\pi}$.
Furthermore, from the definition of $k_\alpha$,
the harmonic modes with $k_\alpha=1$ and their conjugates
satisfy
\begin{align}
    [g\mu,h^\pm]=\pm h^\pm.
\end{align}
In terms of the orthonormal-frame components, these
relations can be rewritten as
\begin{align}
    [g\mu,h_{\hat\theta}] &= ih_{\hat\varphi},\\
    [g\mu,h_{\hat\varphi}] &= -ih_{\hat\theta}.
\end{align}
These are precisely the commutation relations satisfied by the scalar fields considered by Manton~\cite{Manton:1979kb}. 
For $k_\alpha\geq2$, the present decomposition yields additional harmonic modes with nontrivial dependence on the extra-dimensional coordinates, which were not considered in Ref.~\cite{Manton:1979kb}.

\section{Mass spectrum of Kaluza--Klein modes}
\label{sec:spectrum}

\subsection{KK masses of four-dimensional gauge fields}
Substituting Eq.~\eqref{eq:Amodes} into Eq.~\eqref{eq:SYM-quad-expanded} and integrating over $S^2$, we obtain the quadratic terms of $A_\mu$ for each Cartan and root component,
\begin{align}
    S^{(2)}_A=& \int \dd^4 x
    \Bigg[  
     \sum_{i: \text{all Cartan}} ~\sum_{j = 0}^{\infty} 
     \sum_{m = -j }^{j}
     \frac{1}{2} \bigg[
     A^{\mu, i*}_{jm} \big\{ \Box +j(j+1) \big\} A^i_{\mu, jm} 
     \nonumber\\
     &\hspace{56mm}+\Big(\frac{1}{\xi}-1\Big) A^{\mu, i*}_{jm} \partial_\mu \partial^\nu A^i_{\nu, jm}
    \bigg]
    \nonumber\\
    &\quad+
    \sum_{\alpha: ~\text{all roots}} ~\sum_{j = |k_\alpha|}^{\infty} 
     \sum_{m = -j }^{j}
     \frac{1}{2} \bigg[
     A^{\mu, \alpha*}_{jm} \big\{ \Box +j(j+1)-k_\alpha^2 \big\} A^\alpha_{\mu, jm} 
     \nonumber\\
     &\hspace{56mm}+\Big(\frac{1}{\xi}-1\Big) A^{\mu, \alpha *}_{jm} \partial_\mu \partial^\nu A^\alpha_{\nu, jm}
    \bigg]
    \Bigg].
\end{align}
Restoring the radius $R$, the mass spectrum is given by
\begin{align}
 m_A^2=\frac{j(j+1)-k^2}{R^2},\qquad j\geq |k|.
 \label{eq:mA}
\end{align}
This reproduces the result in Ref.~\cite{Asai:2025hdf}. In particular, only the components of charge $k=0$ possess a massless vector mode, corresponding to $j=0$. Therefore, the gauge symmetry remaining in four dimensions in the presence of the background is generated by those generators that commute with the background $\mu$.

\subsection{KK masses of physical scalar fields and NG modes}
By substituting Eq.~\eqref{eq:phimodes} into Eq.~\eqref{eq:SYM-quad-expanded} and integrating over $S^2$, we obtain the quadratic action for each Cartan and root component,
\begin{align}
 S_\phi^{(2)}= & \int \dd^4x\Bigg[-\frac{1}{2}\sum_{i: ~\text{all Cartan}} 
    ~\sum_{j = 1}^{\infty} 
    \sum_{m = -j }^{j}
    \phi^{i~*}_{j,m} \big\{\Box + j(j+1) \big\} \phi^i_{j, m}
    \nonumber\\
    &\hspace{16mm}
    -\frac{1}{2}\sum_{\alpha:~\text{all roots}}
    \sum_{j=|k_\alpha|+1}^\infty\sum_{m=-j}^j
 \phi^{\alpha~*}_{j,m}\big\{\Box+j(j+1)-k_\alpha^2\big\}\phi^\alpha_{jm}
 \Bigg].
 \label{eq:SYM-quad-phi-4dim}
\end{align}
Similarly, using Eq.~\eqref{eq:chimodes}, we obtain
\begin{align}
 S_\chi^{(2)} =&\int\dd^4x\Bigg[-\frac{1}{2}\sum_{i: ~\text{all Cartan}} ~\sum_{j = 1}^{\infty} 
    \sum_{m = -j }^{j}
    \chi^{i~*}_{j, m}  \big\{\Box  + \xi ~j(j+1)\big\} \chi^i_{j, m}
    \nonumber\\
    &\hspace{12mm}-\frac{1}{2}\sum_{\substack{\alpha:~\text{all roots}\\ \text{with}~|k_\alpha|=0}}
 \sum_{\substack{j= 1}}^\infty\sum_{m=-j}^j
 \chi^{\alpha~*}_{j,m}\big\{\Box+\xi ~j(j+1)\big\}\chi^\alpha_{jm}
    \nonumber\\
    &\hspace{12mm}-\frac{1}{2}\sum_{\substack{\alpha:~\text{all roots}\\ \text{with}~|k_\alpha|\geq1}}
 \sum_{\substack{j= |k_\alpha|}}^\infty\sum_{m=-j}^j
 \chi^{\alpha~*}_{j,m}\big\{\Box+\xi(j(j+1)-k_\alpha^2)\big\}\chi^\alpha_{jm}
 \Bigg].
\end{align}
Therefore, the KK masses of $\phi$ and $\chi$ are
\begin{align}
 m_\phi^2&=\frac{j(j+1)-k^2}{R^2},
 \qquad j\geq |k|+1,
 \label{eq:mphi}
 \\
 m_\chi^2&=  \xi\frac{j(j+1)-k^2}{R^2}, \qquad 
 \begin{cases}
     j \geq 1  &~\text{for}~ |k| = 0 
     \\
     j \geq|k| &~\text{for}~ |k| \geq 1
 \end{cases}.
 \label{eq:mchi}
\end{align}
We find that $\phi$ is a physical scalar field with positive mass squared for
every allowed mode, while $\chi$ is the NG mode associated with the massive KK vector fields. Indeed, under an infinitesimal gauge transformation $\delta A^{(y)}=\DD_0\epsilon$ around the background with adjoint-valued
parameter $\epsilon$, only the $\chi$ part in Eq.~\eqref{eq:hodgedecomposition} transforms. The $\chi$ modes have precisely the same range of $j$ as the massive modes of $A_\mu$.

\subsection{KK masses of harmonic modes}
\label{sec:KKmass-h}
We finally consider the quadratic terms of the harmonic modes. In terms of $h^\pm$ defined in Eq.~\eqref{eq:hpm}, the last two terms in Eq.~\eqref{eq:SYM-quad-expanded} can be rewritten as
\begin{align}
 S_h^{(2)}&=\int\Omega~\Tr\left[h^a\Box h_a+\frac{2ig}{\sin\theta}h_\theta(\hat\mu h_\varphi)\right]\nonumber\\
 &=2\int\Omega~\Tr[-h^-\Box h^++g h^-\hat\mu h^+].
\end{align}
Using Eqs.~\eqref{eq:hplus} and \eqref{eq:hminus}, we obtain
\begin{align}
 S_h^{(2)}=-\int\dd^4x\sum_{\alpha:\ k_\alpha\geq1}
 \sum_{m=-k_\alpha+1}^{k_\alpha-1}h_{\alpha,m}^*(\Box-k_\alpha)h_{\alpha,m}.
 \label{eq:hquadratic4D}
\end{align}
The mass-squared term is thus
\begin{align}
 m_h^2=-\frac{k_\alpha}{R^2}\qquad (k_\alpha\geq1).
 \label{eq:mh}
\end{align}
This mass formula agrees with that of Ref.~\cite{Dvali:2001qr}.
Moreover, the number of real tachyonic modes, $2(2k_\alpha-1)$ for each positive-charge root, agrees with the negative-mode counting in Refs.~\cite{Horvathy:1988monopole,Zhang:2011dr}.
The harmonic modes are physical scalar fields and, unlike $\phi$, have negative mass-squared terms.
The presence of harmonic modes implies that the background gauge field is unstable in the pure Yang--Mills theory, in agreement with the known monopole instability condition~\cite{Brandt:1979kk, Coleman:1982cx, Atiyah:1982fa, Randjbar-Daemi:1983zma,Horvathy:1988monopole,Zhang:2011dr}.
We summarize the KK mass spectrum obtained in this section in Tab.~\ref{tab:spectrum}.
To investigate their condensation, we need to consider the potential beyond the quadratic order.

\begin{table}[tbp]
\centering
 \caption{KK mass spectrum of the four-dimensional fields.}
 \label{tab:spectrum}
 \begin{tabular}{llll}
 \hline\hline
 Field & Range of modes & Mass squared & Interpretation \\
 $A_\mu$ & $j\geq |k|$ & $[j(j+1)-k^2]/R^2$ & Vector field \\
 $\phi$ & $j\geq |k|+1$ & $[j(j+1)-k^2]/R^2$ & Scalar fields\\
 $\chi$ & $j\geq |k|,\ \lambda_{kj}>0$ & $\xi[j(j+1)-k^2]/R^2$ & NG mode \\
 $h$ & $k\geq1,\ -k+1\leq m\leq k-1$ & $-k/R^2$ & Scalar fields\\
 \hline\hline
 \end{tabular}
\end{table}

\section{Potential of harmonic modes}
\label{sec:potential}
In Sec.~\ref{sec:spectrum}, we found that the harmonic modes have negative mass-squared terms. To investigate their condensation, we derive the potential of these modes for a general gauge group. 

\subsection{Derivation of the potential}
\label{sec:hpotential}
Since the harmonic modes $h$ have negative mass-squared terms, we consider their potential. From Sec.~\ref{sec:KKmass-h}, we write the four-dimensional action of the harmonic modes as 
\begin{align}
 S_h=\int\dd^4x\left[-\sum_{\substack{\alpha\\k_\alpha\geq1}}
 \sum_{m=-k_\alpha+1}^{k_\alpha-1}h_{\alpha,m}^*\Box h_{\alpha,m}-V_h\right],
\end{align}
where $V_h$ includes the energy of the background field. In the following calculations, we set $R=1$ again as in the preceding sections.

\subsubsection{Constant, quadratic, and cubic terms}
From Eq.~\eqref{eq:SYM-const}, the constant term of the potential is given by
\begin{align}
 V_h^{(0)}=\int \Omy\Tr (\mu^2) = 2\pi|\bm\mu|^2,
 \label{eq:constant}
\end{align}
where $|\bm\mu|^2=\bm\mu\cdot\bm\mu$ and we used the normalization in Eq.~\eqref{eq:tracenorm}. We retain this term  so that the vanishing
of the potential implies the vanishing of the full field strength. From Eq.~\eqref{eq:hquadratic4D}, the quadratic term is
\begin{align}
 V_h^{(2)}=-\sum_{\substack{\alpha\\k_\alpha\geq1}}
 \sum_{m=-k_\alpha+1}^{k_\alpha-1}k_\alpha|h_{\alpha,m}|^2.
 \label{eq:quadraticpotential}
\end{align}
On the other hand, the cubic term in Eq.~\eqref{eq:SYM-cubic} vanishes for the harmonic modes:
\begin{align}
 S_{\mathrm{YM}}\big|_{\mathrm{cubic},\,A=h}
 &=2ig\int\Tr\left[(\dd^{(x)}h+\DD^{(y)}h)\wedge\star(h\wedge h)\right]\nonumber\\
 &=2ig\int\Tr\left[\dd^{(x)}h\wedge\star(h\wedge h)\right]
 \nonumber\\ 
 &=0.
\end{align}
In the second equality, we used $\DD^{(y)}h=0$. The last equality follows because $\dd^{(x)}h$ has one index along $M^4$ and one along $S^2$, whereas $h\wedge h$ has both indices along $S^2$. Thus, there is no cubic interaction involving only the harmonic modes.

\subsubsection{Quartic terms}
From Eq.~\eqref{eq:SYM-quar}, the quartic term of the potential is given by
\begin{align}
 V_h^{(4)}&=-g^2\int \Omy \Tr \left(\frac{[h_\theta,h_\varphi]^2}{\sin^2\theta}\right)\nonumber\\
 &=g^2\int\Omy\Tr\left([h^-,h^+]^2\right),
 \label{eq:quarticinitial}
\end{align}
where we used $[h_{\hat\theta},h_{\hat\varphi}]=-i[h^-,h^+]$. Since $h^-=(h^+)^\dagger$, the commutator $[h^-,h^+]$ is Hermitian and $V_h^{(4)}$ is nonnegative.

Substituting the KK expansions in Eqs.~\eqref{eq:hplus} and \eqref{eq:hminus}, we obtain
\begin{align}
 [h^-,h^+]&=\sum_{\alpha,\beta}\sum_{m,n}
 h_{\beta,n}^*h_{\alpha,m}\calH_{k_\beta n}^*\calH_{k_\alpha m}
 [E_{-\beta},E_\alpha].
 \label{eq:commhh}
\end{align}
Hereafter, the root sums in this subsection run over roots with positive charges $k_\alpha\geq1$, and the mode indices run over the ranges specified in Eq.~\eqref{eq:hallowed}. In the Cartan--Weyl basis, we have
\begin{align}
 [E_{-\beta},E_\alpha]=
 \begin{cases}
 -\bm\alpha\cdot\bm H,&\alpha=\beta,\\
 N_{-\beta,\alpha}E_{\alpha-\beta},&\alpha-\beta\text{ is a root},\\
 0,&\text{otherwise}.
 \end{cases}
 \label{eq:commroot}
\end{align}
The structure constants $N_{\alpha,\beta}$ are defined by $[E_\alpha,E_\beta]=N_{\alpha,\beta}E_{\alpha+\beta}$ when $\alpha+\beta$ is a root. Their modulus squared is given by
\begin{align}
 |N_{\alpha,\beta}|^2 =&\frac{|\bm\alpha|^2}{2}(r+1)(n-1-r),
 \label{eq:rootstringN}
\end{align}
where we consider $E_\beta$ to be the $r$-th state of an $n$-dimensional $\alpha$-string, with $r=0$ corresponding to the lowest-weight state.
They satisfy 
\begin{align}
 N_{\alpha,\beta}= & -N_{\beta,\alpha}=N_{-\beta,-\alpha}^*.
\end{align}
The relative phases of the structure constants are fixed by a consistent choice of root generators. We take $N_{\alpha,\beta}=0$ when $\alpha+\beta$ is not a root. The Cartan contribution for opposite roots is treated separately in Eq.~\eqref{eq:commroot}.

Since the Cartan and root generators are orthogonal under the trace in Eq.~\eqref{eq:tracenorm}, the trace of the square of Eq.~\eqref{eq:commhh} is the sum of two contributions. Explicitly, we obtain
\begin{align}
 &\Tr([E_{-\delta},E_\gamma][E_{-\beta},E_\alpha])\nonumber\\
 &\quad=\frac12(\bm\alpha\cdot\bm\gamma)\delta_{\alpha\beta}\delta_{\gamma\delta}
 +\frac12 N_{-\delta,\gamma}N_{-\beta,\alpha}\delta_{\alpha-\beta+\gamma-\delta,0}.
 \label{eq:tracequartic}
\end{align}
The first term comes from the product of two Cartan generators and the second from the product of two root generators. In particular, the second term is nonzero only when $\alpha-\beta$ and $\gamma-\delta$ are opposite roots.

The remaining calculation is the integration of the product of four harmonic mode functions. Substituting Eq.~\eqref{eq:Hfunction} into the integral, we obtain
\begin{align}
 &\int\Omy
 \calH_{k_4m_4}^*\calH_{k_3m_3}\calH_{k_2m_2}^*\calH_{k_1m_1}
 \nonumber\\
 =&\frac{\prod_{i=1}^4 C_{k_i m_i}}{(2\pi)^2}
 \int_0^{2\pi}\dd\varphi\,e^{i(m_1-m_2+m_3-m_4)\varphi}\int_0^\pi \dd\theta\,
 \left(\tan\frac{\theta}{2}\right)^{-\bar m}(\sin\theta)^{\bar k-3}
 \nonumber\\
 =& \frac{\prod_{i=1}^4 C_{k_i m_i}}{2\pi}
\delta_{m_1-m_2+m_3-m_4, 0}
~2^{\bar k-3}B\left(\frac{\bar k-\bar m}{2}-1,
 \frac{\bar k+\bar m}{2}-1\right),
 \label{eq:quartic-angular-integral}
\end{align}
where $\bar k\equiv\sum_{i=1}^4 k_i$ and $\bar m\equiv\sum_{i=1}^4 m_i$.
From Eq.~\eqref{eq:Hnorm}, we define a new constant, 
\begin{align}
 D_{k_1,k_2,k_3,k_4}^{m_1,m_2,m_3,m_4}
 \equiv\frac{B\left(\frac{\bar k-\bar m}{2}-1,
 \frac{\bar k+\bar m}{2}-1\right)}
 {\sqrt{\prod_{i=1}^4B(k_i-m_i,k_i+m_i)}}.
 \label{eq:betaD}
\end{align}
Using this constant, we obtain
\begin{align}
 &\int\Omy \calH_{k_4m_4}^*\calH_{k_3m_3}\calH_{k_2m_2}^*\calH_{k_1m_1}=(-1)^{\bar k}\frac{\delta_{m_1-m_2+m_3-m_4,0}}{4\pi}
 D_{k_1,k_2,k_3,k_4}^{m_1,m_2,m_3,m_4}.
 \label{eq:overlap}
\end{align}
Equation \eqref{eq:overlap} applies to both the Cartan and root contributions in Eq.~\eqref{eq:tracequartic}.
The corresponding quartic overlap integrals for modes with the same charge were calculated in Ref.~\cite{Ridgway:1995ke}.

\subsection{Potential of harmonic modes}
Combining the above results, we obtain the potential of the harmonic modes as
\begin{align}
 V_h&=V_h^{(0)}+V_h^{(2)}+V_h^{(4)}.
 \label{eq:potential-decomposition}
\end{align}
In terms of the four-dimensional scalar fields, it is explicitly given by
\begin{align}
 V_h={}&2\pi|\bm\mu|^2
 -\sum_\alpha\sum_m k_\alpha|h_{\alpha,m}|^2\nonumber\\
 &+\frac{g^2}{8\pi}\sum_{\alpha,\beta}\sum_{m_1,m_2,m_3,m_4}
 (\bm\alpha\cdot\bm\beta)
 h_{\alpha,m_1}h_{\alpha,m_2}^*h_{\beta,m_3}h_{\beta,m_4}^*\nonumber\\
 &\hspace{36mm}\times
 D_{k_\alpha,k_\alpha,k_\beta,k_\beta}^{m_1,m_2,m_3,m_4}
 \delta_{m_1-m_2+m_3-m_4,0}\nonumber\\
 &+\frac{g^2}{8\pi}\sum_{\alpha,\beta,\gamma,\delta}\sum_{m_1,m_2,m_3,m_4}
 N_{-\delta,\gamma}N_{-\beta,\alpha}
 h_{\alpha,m_1}h_{\beta,m_2}^*h_{\gamma,m_3}h_{\delta,m_4}^*\nonumber\\
 &\hspace{36mm}\times
 D_{k_\alpha,k_\beta,k_\gamma,k_\delta}^{m_1,m_2,m_3,m_4}
 \delta_{m_1-m_2+m_3-m_4,0}\,\delta_{\alpha-\beta+\gamma-\delta,0}.
 \label{eq:fullharmonicpotential}
\end{align}
The sums are restricted to roots with $k_\alpha\geq1$ and to the allowed values of the mode indices for each field: $-k+1\leq m\leq k-1$. The two quartic terms correspond to the Cartan and root contributions, respectively. The above expression is given for $R=1$. The dependence on the radius is restored by multiplying the right-hand side of Eq.~\eqref{eq:fullharmonicpotential} by $1/R^2$, with $g$, $\bm\mu$, and the canonically normalized coefficients of the coordinate one-form $h$ kept fixed.

For example, Eq.~\eqref{eq:betaD} gives $D_{1111}^{0000}=1$ and $D_{2222}^{0000}=6/5$. Since the harmonic mode with $k=1$ has only $m=0$, the potential restricted to the $k=1$ modes corresponds to the harmonic sector satisfying the CSDR condition discussed in Sec.~\ref{sec:harmonics}.  
The terms involving higher charges describe the interactions of additional tachyonic modes. Quartic interactions of tachyonic modes were calculated for a specific $SU(3)$ background in Ref.~\cite{Dvali:2001qr}, while Eq.~\eqref{eq:fullharmonicpotential} gives the potential for a general root system, including couplings between multiplets of different charges. 
Equation~\eqref{eq:fullharmonicpotential} can therefore be used to study harmonic-mode condensation for different gauge groups by specifying the background and the root system.

We note that Eq.~\eqref{eq:fullharmonicpotential} is the scalar potential evaluated at $\phi=\chi=0$. Thus, a minimum of $V_h$ is not necessarily a stationary point of the full Yang--Mills action. This consistency is important when discussing the condensation of the harmonic modes, and will be examined explicitly in
Sec.~\ref{sec:su3-consistency}.

\section{Application to \texorpdfstring{$SU(3)$}{SU(3)} gauge theory}
\label{sec:application}
We apply the potential obtained in Sec.~\ref{sec:potential} to two examples of $SU(3)$ gauge theory. We consider backgrounds that break $SU(3)$ to $SU(2)\times U(1)$ and $U(1)\times U(1)$, respectively. In the latter case, harmonic modes with different values of $k_\alpha$ appear. In this section, we set $R=g=1$.

We choose the simple roots and the remaining positive root as
\begin{align}
    \bm\alpha_1&=\left(\frac12,\frac{\sqrt3}{2}\right),\qquad
    \bm\alpha_2=\left(\frac12,-\frac{\sqrt3}{2}\right),\nonumber\\
    \bm\alpha_3&=\bm\alpha_1+\bm\alpha_2=(1,0).
    \label{eq:su3-roots}
\end{align}
With the normalization in Eq.~\eqref{eq:tracenorm}, we have
\begin{align}
    |\bm\alpha_1|^2&=|\bm\alpha_2|^2=|\bm\alpha_3|^2=1,\nonumber\\
    \bm\alpha_1\cdot\bm\alpha_2&=-\frac12,\qquad
    \bm\alpha_1\cdot\bm\alpha_3=\bm\alpha_2\cdot\bm\alpha_3=\frac12,\nonumber\\
    |N_{-\alpha_1,\alpha_3}|^2&=|N_{-\alpha_2,\alpha_3}|^2=\frac12.
    \label{eq:su3-rootproducts}
\end{align}

\subsection{Case I: \texorpdfstring{$SU(3)\to SU(2)\times U(1)$}{SU(3) -> SU(2) x U(1)}}
\label{sec:su3-case1}
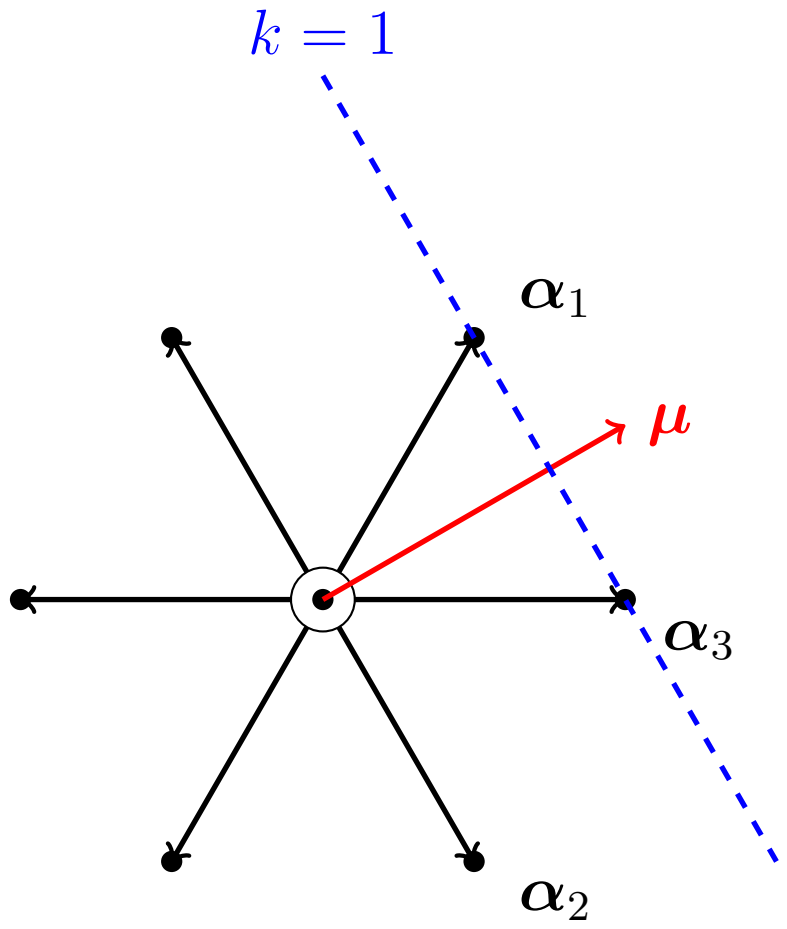
\begin{figure}[tbp]
    \centering
    \begin{tikzpicture}[scale=2]
        \foreach \a in {0,60,120,180,240,300}{
            \draw[->,black,line width=1pt] (0,0)--(\a:1);
            \fill (\a:1) circle (1pt);
        }
        \filldraw[fill=white,draw=black] (0,0) circle (3pt);
        \fill (0,0) circle (1pt);
        \node[anchor=west] at (60:1.15) {$\bm\alpha_1$};
        \node[anchor=west] at (-60:1.15) {$\bm\alpha_2$};
        \node[anchor=north west] at (0:1.05) {$\bm\alpha_3$};
        \draw[->,red,line width=1pt] (0,0)--(1,{1/sqrt(3)});
        \node[anchor=west,red] at (1,{1/sqrt(3)}) {$\bm\mu$};
        \draw[dashed,blue,line width=1pt] (0,{sqrt(3)})--(1.5,{-sqrt(3)/2});
        \node[above,blue] at (0,{sqrt(3)}) {$k=1$};
    \end{tikzpicture}
    \caption{Root diagram and background for Case I.}
    \label{fig:su3-background1}
\end{figure}

First, we take the background to be
\begin{align}
    \bm\mu=\left(1,\frac{1}{\sqrt3}\right).
    \label{eq:su3-background1}
\end{align}
The charges of the positive roots are $(k_{\alpha_1},k_{\alpha_2},k_{\alpha_3})=(1,0,1)$, as shown in Fig.~\ref{fig:su3-background1}. Since the Cartan generators and $E_{\pm\alpha_2}$ have zero charge, the background breaks $SU(3)$ to $SU(2)_{\alpha_2} \times U(1)$.

The harmonic modes are given by
\begin{align}
    h^+={}&h_{\alpha_1,0}(x)\calH_{10}E_{\alpha_1}
    +h_{\alpha_3,0}(x)\calH_{10}E_{\alpha_3},
    \label{eq:su3-harmonic1}
\end{align}
where $\calH_{10}=1/\sqrt{4\pi}$. These two complex scalar fields form a doublet under the unbroken $SU(2)_{\alpha_2}$. We define
\begin{align}
    h_1=\begin{pmatrix}h_{\alpha_1,0}\\h_{\alpha_3,0}\end{pmatrix},
    \qquad |h_1|^2=h_1^\dagger h_1.
\end{align}
Using $D_{1111}^{0000}=1$ and Eq.~\eqref{eq:su3-rootproducts}, we obtain the quartic contribution from Eq.~\eqref{eq:fullharmonicpotential} as
\begin{align}
    V_h^{(4)}&=\frac{1}{8\pi}\left(
    |h_{\alpha_1,0}|^4+|h_{\alpha_3,0}|^4
    +2|h_{\alpha_1,0}|^2|h_{\alpha_3,0}|^2\right)\nonumber\\
    &=\frac{1}{8\pi}|h_1|^4.
\end{align}
The constant term is $2\pi|\bm\mu|^2=8\pi/3$, and both modes have mass squared $-1$. Therefore, the potential is
\begin{align}
    V_h(h_1)&=\frac{8\pi}{3}-|h_1|^2+\frac{1}{8\pi}|h_1|^4\nonumber\\
    &=\frac{1}{8\pi}\left(|h_1|^2-4\pi\right)^2+\frac{2\pi}{3}.
    \label{eq:su3-potential1}
\end{align}
This is the potential obtained by Manton in Ref.~\cite{Manton:1979kb}, after accounting for the normalization of the scalar field and the trace. This potential is also discussed in Ref.~\cite{Iso:2021nas}. The minimum is given by
\begin{align}
    |\langle h_1\rangle|^2=4\pi,\qquad V_{h,\min}=\frac{2\pi}{3}.
    \label{eq:su3-minimum1}
\end{align}

\subsection{Case II: \texorpdfstring{$SU(3)\to U(1)\times U(1)$}{SU(3) -> U(1) x U(1)}}
\label{sec:su3-case2}
\begin{figure}[tbp]
    \centering
    \begin{tikzpicture}[scale=2]
        \foreach \a in {0,60,120,180,240,300}{
            \draw[->,black,line width=1pt] (0,0)--(\a:1);
            \fill (\a:1) circle (1pt);
        }
        \filldraw[fill=white,draw=black] (0,0) circle (3pt);
        \fill (0,0) circle (1pt);
        \node[anchor=west] at (60:1.15) {$\bm\alpha_1$};
        \node[anchor=west] at (-60:1.15) {$\bm\alpha_2$};
        \node[anchor=north west] at (1.02,-0.06) {$\bm\alpha_3$};
        \draw[->,red,line width=1pt] (0,0)--(2,0);
        \node[anchor=west,red] at (2,0) {$\bm\mu$};
        \draw[dashed,blue,line width=1pt] (0.5,-1.25)--(0.5,1.25);
        \node[above,blue] at (0.5,1.25) {$k=1$};
        \draw[dashed,blue,line width=1pt] (1,-0.55)--(1,0.55);
        \node[above,blue] at (1,0.55) {$k=2$};
    \end{tikzpicture}
    \caption{Root diagram and background for Case II.}
    \label{fig:su3-background2}
\end{figure}
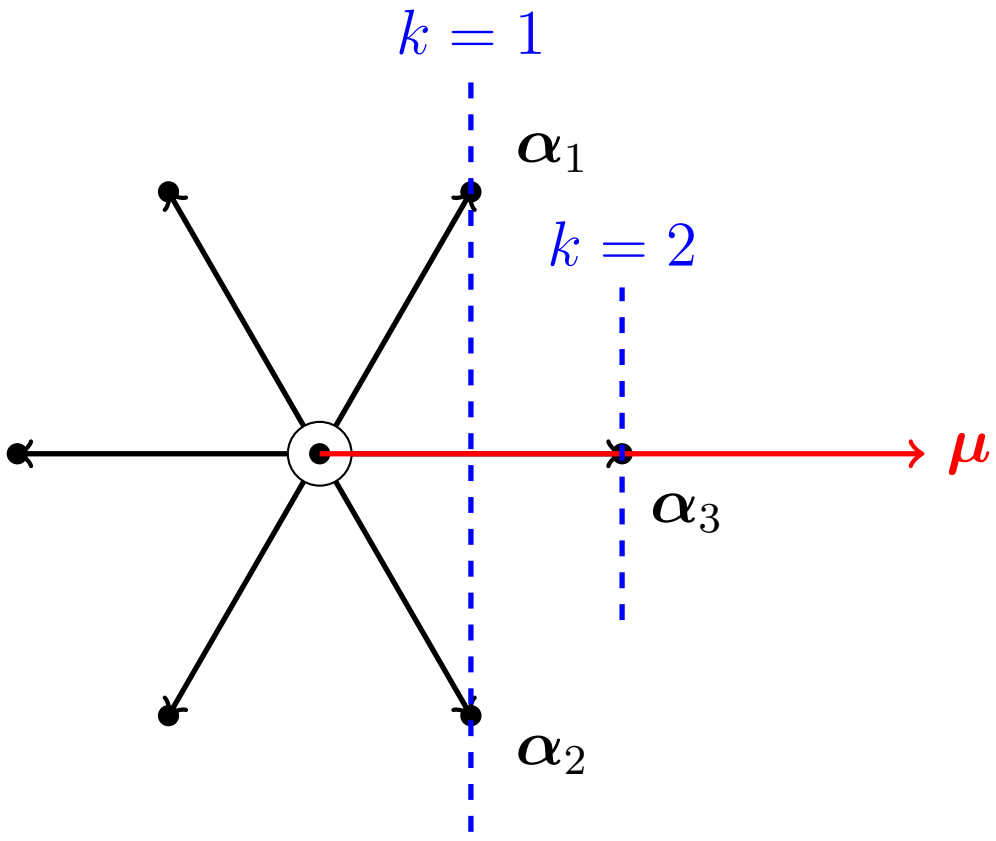

Next, we take the background to be
\begin{align}
    \bm\mu=(2,0)=2\bm\alpha_3.
    \label{eq:su3-background2}
\end{align}
The charges are $(k_{\alpha_1},k_{\alpha_2},k_{\alpha_3})=(1,1,2)$, as shown in Fig.~\ref{fig:su3-background2}. The same $SU(3)$ monopole background has been considered in Refs.~\cite{Burgess:2008yx,Iso:2021nas}. Since none of the roots has zero charge, the gauge symmetry in the presence of the background is $U(1)\times U(1)$.

In this case, the harmonic modes are
\begin{align}
    h^+={}&h_{\alpha_1,0}(x)\calH_{10}E_{\alpha_1}
    +h_{\alpha_2,0}(x)\calH_{10}E_{\alpha_2}\nonumber\\
    &+\sum_{m=-1}^1 h_{\alpha_3,m}(x)\calH_{2m}E_{\alpha_3}.
    \label{eq:su3-harmonic2}
\end{align}
We collect the fields with $k=1$ and $k=2$ into
\begin{align}
    h_1&=\begin{pmatrix}h_{\alpha_1,0}\\h_{\alpha_2,0}\end{pmatrix},
    \qquad h_2=\begin{pmatrix}h_{\alpha_3,1}\\h_{\alpha_3,0}\\h_{\alpha_3,-1}\end{pmatrix}.
    \label{eq:su3-h1h2}
\end{align}
Here, $h_1$ is not a doublet of a four-dimensional $SU(2)$ gauge symmetry. The three components of $h_2$ correspond to the $j=1$ harmonic modes in terms of $\calY_{jjm}$. We use $|h_i|^2=h_i^\dagger h_i$.

\subsubsection{The potential}
The quadratic and constant terms are given by
\begin{align}
    V_h^{(0)}+V_h^{(2)}=8\pi-|h_1|^2-2|h_2|^2.
\end{align}
For the quartic terms, the relevant overlap coefficients in Eq.~\eqref{eq:betaD} are
\begin{align}
    &D_{1111}^{0000}=1,\qquad
    D_{2211}^{mm00}=D_{2112}^{m00m}=1,\nonumber\\
    &D_{2222}^{1111}=D_{2222}^{-1,-1,-1,-1}=\frac95,
    \qquad D_{2222}^{0000}=\frac65,\nonumber\\
    &D_{2222}^{1100}=D_{2222}^{-1,-1,0,0}=\frac9{10},\nonumber\\
    &D_{2222}^{1,0,-1,0} = \frac35,
    \qquad D_{2222}^{1,1,-1,-1}=\frac3{10},
    \label{eq:su3-overlap-coefficients}
\end{align}
where $m=-1,0,1$. The other coefficients required for the potential follow by simultaneous permutations of the charge and mode indices in Eq.~\eqref{eq:betaD}, subject to the selection rule in Eq.~\eqref{eq:overlap}.

Using these coefficients and Eq.~\eqref{eq:su3-rootproducts}, the Cartan contribution to the quartic potential is given by
\begin{align}
    V_{h,\mathrm{Cartan}}^{(4)}=\frac{1}{8\pi}\Big[&
    |h_{\alpha_1,0}|^4+|h_{\alpha_2,0}|^4
    -|h_{\alpha_1,0}|^2|h_{\alpha_2,0}|^2\nonumber\\
    &+|h_1|^2|h_2|^2+\frac95|h_2|^4-\frac35|s_0|^2\Big],
    \label{eq:su3-quartic-cartan}
\end{align}
where we define the spin-zero combination
\begin{align}
    s_0\equiv h_{\alpha_3,0}^2-2h_{\alpha_3,1}h_{\alpha_3,-1}.
    \label{eq:su3-s0}
\end{align}
The root contribution originates from the commutators involving $E_{\pm\alpha_3}$ and $E_{\mp\alpha_1}$ or $E_{\mp\alpha_2}$. It is given by
\begin{align}
    V_{h,\mathrm{root}}^{(4)}=\frac{1}{8\pi}|h_1|^2|h_2|^2.
    \label{eq:su3-quartic-root}
\end{align}
Combining these contributions, we obtain
\begin{align}
    V_h={}&8\pi-|h_1|^2-2|h_2|^2\nonumber\\
    &+\frac{1}{8\pi}\Big[\frac14|h_1|^4
    +\frac34\left(|h_{\alpha_1,0}|^2-|h_{\alpha_2,0}|^2\right)^2\nonumber\\
    &\hspace{23mm}+2|h_1|^2|h_2|^2+\frac95|h_2|^4-\frac35|s_0|^2\Big].
    \label{eq:su3-potential2}
\end{align}
In contrast to Case I, the potential contains interactions involving the harmonic modes with $k=2$. On the subspace $h_2=0$, this potential reproduces the symmetric Higgs potential of Ref.~\cite{Iso:2021nas}, up to normalization.

\subsubsection{Minima of the harmonic potential}
\label{sec:su3-minima2}
To investigate the minima of Eq.~\eqref{eq:su3-potential2}, we first consider the dependence on the relative magnitudes and phases of the components at fixed $|h_1|^2$ and $|h_2|^2$. We have
\begin{align}
    \left(|h_{\alpha_1,0}|^2-|h_{\alpha_2,0}|^2\right)^2&\geq0,\nonumber\\
    |s_0|&\leq |h_{\alpha_3,0}|^2
    +2|h_{\alpha_3,1}||h_{\alpha_3,-1}|\nonumber\\
    &\leq |h_2|^2.
\end{align}
Both bounds can be saturated simultaneously, for any fixed values of the two norms. The first is saturated when $|h_{\alpha_1,0}|=|h_{\alpha_2,0}|$. The second requires $|h_{\alpha_3,1}|=|h_{\alpha_3,-1}|$ and, when all three components of $h_2$ are nonzero,
\begin{align}
    2a_0-a_1-a_{-1}=\pi\pmod{2\pi},
\end{align}
where $h_{\alpha_3,m}=|h_{\alpha_3,m}|e^{ia_m}$.

Defining $X=|h_1|^2$ and $Y=|h_2|^2$, we obtain the lower bound of the potential at fixed $X$ and $Y$ as
\begin{align}
    V_{\mathrm{red}}(X,Y)=8\pi-X-2Y
    +\frac{1}{8\pi}\left(\frac14 X^2+2XY+\frac65Y^2\right).
    \label{eq:su3-reduced-potential}
\end{align}
In particular, the difference between the original potential and this lower bound is
\begin{align}
    V_h-V_{\mathrm{red}}={}&\frac{3}{32\pi}
    \left(|h_{\alpha_1,0}|^2-|h_{\alpha_2,0}|^2\right)^2\nonumber\\
    &+\frac{3}{40\pi}\left(Y^2-|s_0|^2\right)\geq0.
    \label{eq:su3-potential-bound}
\end{align}
Thus, a minimum of $V_{\mathrm{red}}$ on $X,Y\geq0$, with the bounds saturated, gives a minimum of $V_h$, including variations of the relative magnitudes and phases of the fields.

In the interior of this region, the stationary conditions are
\begin{align}
    \frac{\partial V_{\mathrm{red}}}{\partial X}&=-1+\frac{1}{8\pi}\left(\frac12 X+2Y\right)=0,\nonumber\\
    \frac{\partial V_{\mathrm{red}}}{\partial Y}&=-2+\frac{1}{8\pi}\left(2X+\frac{12}{5}Y\right)=0.
\end{align}
These conditions give $(X,Y)=8\pi(4/7,5/14)$. The Hessian with respect to $X$ and $Y$ is
\begin{align}
    \frac{1}{8\pi}\begin{pmatrix}\frac12&2\\2&\frac{12}{5}\end{pmatrix},
    \label{eq:su3-reduced-hessian}
\end{align}
whose determinant is negative. Therefore, the configuration with both $h_1$ and $h_2$ condensed and the bounds saturated is a saddle point.

On the boundary $Y=0$, the minimum occurs at $X=16\pi$, and
\begin{align}
    \left.\frac{\partial V_{\mathrm{red}}}{\partial Y}\right|_{(16\pi,0)}=2>0.
\end{align}
Hence, this configuration is a local minimum. Moreover, since $V_h=0$ at this point and the full potential is nonnegative, it is a global minimum.

On the other boundary $X=0$, the minimum occurs at $Y=(5/6)8\pi$, and
\begin{align}
    \left.\frac{\partial V_{\mathrm{red}}}{\partial X}\right|_{(0,(5/6)8\pi)}=\frac23>0.
\end{align}
This gives another local minimum of the harmonic potential. The origin is unstable because both quadratic terms are negative. We summarize these configurations in Tab.~\ref{tab:su3-harmonic-minima}.

\begin{table}[tbp]
    \centering
    \caption{Extrema of the harmonic potential in Case II with the bounds in Eq.~\eqref{eq:su3-potential-bound} saturated.}
    \label{tab:su3-harmonic-minima}
    \renewcommand{\arraystretch}{1.5}
    \begin{tabular}{lcccc}
        \hline\hline
        Condensation & $X/(8\pi)$ & $Y/(8\pi)$ & $V_h/(8\pi)$ & Classification\\
        \hline
        $h_1$ & $2$ & $0$ & $0$ & Global minimum\\
        $h_2$ & $0$ & $5/6$ & $1/6$ & Local minimum\\
        $h_1$ and $h_2$ & $4/7$ & $5/14$ & $5/14$ & Saddle point\\
        None & $0$ & $0$ & $1$ & Unstable\\
        \hline\hline
    \end{tabular}
\end{table}

\subsection{Consistency with the six-dimensional Yang--Mills equations}
\label{sec:su3-consistency}
The analysis in Secs.~\ref{sec:su3-case1} and~\ref{sec:su3-case2} is restricted to the harmonic sector. We now examine whether the configurations at the minima of $V_h$ satisfy the six-dimensional Yang--Mills equations when $\phi=\chi=0$.

For a four-dimensionally invariant configuration with $A_\mu=0$, we denote the full internal gauge connection by $\mathcal A=\bar A+\langle h\rangle$ and its field strength by
\begin{align}
    \mathcal{F}^{(y)}=\dd^{(y)}\mathcal A-i\mathcal A\wedge\mathcal A=f(\theta,\varphi)\Omy.
    \label{eq:su3-f-definition}
\end{align}
Denoting by $\DD_{\mathcal A}$ the covariant exterior derivative in Eq.~\eqref{eq:definition-D} with $\bar A$ replaced by $\mathcal A$, variation of the six-dimensional Yang--Mills action gives $\DD_{\mathcal A}\star\mathcal F=0$.
Using $\star\mathcal F=f\Omx$ and Eq.~\eqref{eq:Dcomponents} with $\bar A$ replaced by $\mathcal A$, the Yang--Mills equations reduce to
\begin{align}
    \partial_a f-i[\mathcal A_a,f]=0,
    \qquad a=\theta,\varphi.
    \label{eq:su3-full-eom}
\end{align}
Furthermore, retaining the background contribution to the potential gives
\begin{align}
    V_h=\int\Omy\Tr(f^2)\geq0.
    \label{eq:su3-positive-potential}
\end{align}
In particular, $V_h=0$ implies $\mathcal{F}^{(y)}=0$, which is sufficient for Eq.~\eqref{eq:su3-full-eom}.

\subsubsection{Condensation in Case I}

For Case~I, we choose a representative of the minimum in
Eq.~\eqref{eq:su3-minimum1} as
\begin{align}
    \langle h_{\alpha_1,0}\rangle=\sqrt{4\pi},\qquad
    \langle h_{\alpha_3,0}\rangle=0.
\end{align}
Then, we obtain $\langle h^+\rangle=E_{\alpha_1}$.
To reconstruct the gauge connection, we define the generators
\begin{align}
    T_1^\alpha&=\frac{E_\alpha+E_{-\alpha}}{\sqrt2},\qquad
    T_2^\alpha=\frac{E_\alpha-E_{-\alpha}}{i\sqrt2},\qquad
    T_3^\alpha=\bm\alpha\cdot\bm H,
    \label{eq:su3-root-su2}
\end{align}
which satisfy $[T_i^\alpha,T_j^\alpha]
=i\epsilon_{ijk}T_k^\alpha$ for the roots of $SU(3)$
in our normalization.
The full gauge connection after the condensation is given by
\begin{align}
    \mathcal A={}&T_1^{\alpha_1}\dd\theta
    +\left(T_2^{\alpha_1}\sin\theta
    +T_3^{\alpha_1}\cos\theta
    +\mu_{\mathrm{res}}\cos\theta\right)\dd\varphi,
    \nonumber\\
    \mu_{\mathrm{res}}&=(\bm\mu-\bm\alpha_1)\cdot\bm H.
    \label{eq:su3-connection1}
\end{align}
Since $\mu_{\mathrm{res}}$ commutes with all three
$T_i^{\alpha_1}$, the field strength is given by
\begin{align}
    \mathcal{F}^{(y)}=-\mu_{\mathrm{res}}\Omy.
    \label{eq:su3-curvature1}
\end{align}
This configuration satisfies Eq.~\eqref{eq:su3-full-eom}
because $\mu_{\mathrm{res}}$ is constant and commutes
with $\mathcal A$.
The value of the potential is
$2\pi|\bm\mu_{\mathrm{res}}|^2=2\pi/3$,
in agreement with Eq.~\eqref{eq:su3-minimum1}.

Furthermore, the part of the connection associated with
$T_i^{\alpha_1}$ can be removed by a gauge transformation.
In fact, introducing
\begin{align}
    U=e^{-i\varphi T_3^{\alpha_1}}
      e^{-i\theta T_1^{\alpha_1}},
\end{align}
we obtain
\begin{align}
    \mathcal A
    =iU^{-1}\dd U+\mu_{\mathrm{res}}\cos\theta\,\dd\varphi.
\end{align}
Thus, under the gauge transformation,
\begin{align}
    \mathcal A\longrightarrow\mathcal A'
    &=U\mathcal A U^{-1}+iU\dd U^{-1}
    \nonumber\\
    &=\mu_{\mathrm{res}}\cos\theta\,\dd\varphi.
    \label{eq:su3-residual-connection1}
\end{align}
Therefore, the condensation of the harmonic mode can be
interpreted as a change of the background field from
$\mu$ to $\mu_{\mathrm{res}}$.

The residual Cartan vector and its inner products
with the three positive roots are
\begin{align}
    \bm\mu_{\mathrm{res}}&=\bm\mu-\bm\alpha_1
    =\left(\frac12,-\frac{1}{2\sqrt3}\right),
    \nonumber\\
    \bm\mu_{\mathrm{res}}\cdot\bm\alpha_1&=0,\qquad
    \bm\mu_{\mathrm{res}}\cdot\bm\alpha_2=\frac12,\qquad
    \bm\mu_{\mathrm{res}}\cdot\bm\alpha_3=\frac12.
    \label{eq:su3-residual-charges1}
\end{align}
Compared with the initial charges
$(\bm\mu\cdot\bm\alpha_1,\bm\mu\cdot\bm\alpha_2,
\bm\mu\cdot\bm\alpha_3)=(1,0,1)$,
the condensation changes the charges to
$(0,\tfrac12,\tfrac12)$.
In other words, the roles of $\bm\alpha_1$ and
$\bm\alpha_2$ are interchanged, while the nonzero charges are reduced by a factor of two. The residual charges satisfy the adjoint quantization condition and the monopole stability criterion~\cite{Brandt:1979kk,Horvathy:1988monopole,Burgess:2008yx,Zhang:2011dr}.

The unbroken gauge algebra after the condensation
is determined by the centralizer of $\mu_{\mathrm{res}}$.
We thus obtain the following pattern of gauge symmetry
breaking and restoration:
\begin{align}
    SU(3)
    \overset{\text{background}}{\longrightarrow}
    SU(2)_{\alpha_2}\times U(1)
    \overset{\text{condensation}}{\longrightarrow}
    SU(2)_{\alpha_1}\times U(1),
    \label{eq:su3-breaking-restoration1}
\end{align}
where the $SU(2)$ subgroup after the condensation
is different from that preserved by the original
background field.

If we consider only the massless gauge fields before the condensation, the vacuum expectation value of the scalar doublet breaks $SU(2)\times U(1) \to U(1)$, as in the dimensional reduction of Ref.~\cite{Manton:1979kb}.
In contrast, when the full KK tower is taken into account, some of the originally massive vector modes become massless after the condensation. Our result confirms the symmetry-restoration pattern proposed in Ref.~\cite{Iso:2021nas}. Here, we explicitly identify the restored gauge symmetry by reconstructing the gauge connection after the condensation.

\subsubsection{\texorpdfstring{$h_1$ condensation in Case II}{h1 condensation in Case II}}
For the global minimum in Case II, we choose
\begin{align}
    \langle h_1\rangle=\begin{pmatrix}\sqrt{8\pi}\\\sqrt{8\pi}\end{pmatrix},
    \qquad \langle h_2\rangle=0.
\end{align}
In this case, the minimum of the potential is zero, and hence the full field strength vanishes. To see this explicitly, we obtain
\begin{align}
    \langle h^+\rangle=\sqrt2(E_{\alpha_1}+E_{\alpha_2}).
\end{align}
We define
\begin{align}
    \widetilde T_1&=\sqrt2(T_1^{\alpha_1}+T_1^{\alpha_2}),\nonumber\\
    \widetilde T_2&=\sqrt2(T_2^{\alpha_1}+T_2^{\alpha_2}),\nonumber\\
    \widetilde T_3&=2(T_3^{\alpha_1}+T_3^{\alpha_2}).
\end{align}
Using $[E_{\alpha_1},E_{-\alpha_2}]=[E_{\alpha_2},E_{-\alpha_1}]=0$, one finds that these generators satisfy $[\widetilde T_i,\widetilde T_j]=i\epsilon_{ijk}\widetilde T_k$. The full gauge connection becomes
\begin{align}
    \mathcal A=\widetilde T_1\dd\theta
    +(\widetilde T_2\sin\theta+\widetilde T_3\cos\theta)\dd\varphi.
    \label{eq:su3-flat-connection}
\end{align}
By the same argument with $T^{\alpha_1}_i$ replaced by $\widetilde{T}_i$, we obtain 
\begin{align}
    \mathcal A=iU^{-1}\dd U,
\end{align}
which is locally gauge-equivalent to the zero connection. 
Since $S^2$ is simply connected, any smooth flat
connection on $S^2$ is globally gauge-equivalent
to the zero connection~\cite{Kobayashi:1963,Jeffrey:2005}.
Thus, the original $SU(3)$ gauge symmetry is
fully restored, as in the restoration discussed in Ref.~\cite{Iso:2021nas}:
\begin{align}
    SU(3)\xrightarrow{\mathrm{background}} U(1)\times U(1)
    \xrightarrow{\langle h_1\rangle}SU(3).
\end{align}
Since $\mathcal{F}^{(y)}=0$, this configuration is a global minimum of the full internal Yang--Mills energy as well as of the harmonic potential.

\subsubsection{\texorpdfstring{$h_2$ condensation in Case II}{h2 condensation in Case II}}
The second local minimum of the harmonic potential is of particular interest because it involves a mode with $k=2$. We choose the following representative:
\begin{align}
    \langle h_1\rangle=0,\qquad
    \langle h_2\rangle=\begin{pmatrix}0\\-\sqrt{(5/6)8\pi}\\0\end{pmatrix}.
    \label{eq:su3-h2-vev}
\end{align}
Using $\calH_{20}=-\sqrt{3/(8\pi)}\sin\theta$, we obtain
\begin{align}
    \langle h^+\rangle=\sqrt{\frac52}\sin\theta\,E_{\alpha_3}.
\end{align}
The corresponding full gauge connection is
\begin{align}
    \mathcal A={}&\sqrt{\frac52}\sin\theta\,T_1^{\alpha_3}\dd\theta\nonumber\\
    &+\left(2T_3^{\alpha_3}\cos\theta
    +\sqrt{\frac52}\sin^2\theta\,T_2^{\alpha_3}\right)\dd\varphi.
    \label{eq:su3-h2-connection}
\end{align}
Its field strength is
\begin{align}
    \mathcal{F}^{(y)}=\left(-2+\frac52\sin^2\theta\right)T_3^{\alpha_3}\Omy.
    \label{eq:su3-h2-fieldstrength}
\end{align}
This configuration does not satisfy Eq.~\eqref{eq:su3-full-eom}.

We can also demonstrate the failure of the stationary condition directly in terms of the physical scalar field $\phi$. To this end, we consider a variation of its Cartan component along $T_3^{\alpha_3}$, keeping the harmonic and NG fields fixed. Since this component has $k=0$, Eq.~\eqref{eq:coexact} gives
\begin{align}
    \delta\mathcal A=-\star^{(y)}\dd\delta\phi.
\end{align}
Under this variation, the full field strength changes as
\begin{align}
    \delta\mathcal{F}^{(y)}={}&\dd\delta\mathcal A
    -i(\mathcal A\wedge\delta\mathcal A+\delta\mathcal A\wedge\mathcal A).
\end{align}
The commutator term has no component along $T_3^{\alpha_3}$ and therefore does not contribute to the variation $\delta V=2\int_{S^2}\Omy\Tr(f\delta f)$ of the potential in Eq.~\eqref{eq:su3-positive-potential}. Writing $\bm L^2=\bm J^{(0)2}$, the relevant component is
\begin{align}
    (\delta f)_{T_3^{\alpha_3}}=-\bm L^2\delta\phi_{T_3^{\alpha_3}},
\end{align}
where the subscripts denote the coefficients of $T_3^{\alpha_3}$.
The field strength in Eq.~\eqref{eq:su3-h2-fieldstrength} can be expressed in terms of ordinary spherical harmonics as
\begin{align}
    f=\left(-\frac{2\sqrt\pi}{3}Y_{00}
    -\frac{10\sqrt\pi}{3\sqrt5}Y_{20}\right)T_3^{\alpha_3}.
    \label{eq:su3-h2-f-expansion}
\end{align}
We vary the canonically normalized $j=2$, $m=0$ mode of $\phi$,
\begin{align}
    \delta\phi=\frac{\delta\phi_{20}}{\sqrt6}Y_{20}T_3^{\alpha_3},
\end{align}
where the normalization follows from Eq.~\eqref{eq:phimodes}. Using $\bm L^2Y_{20}=6Y_{20}$ and $\Tr[(T_3^{\alpha_3})^2]=1/2$, the variation of the full scalar potential at this configuration is
\begin{align}
    \delta V&=2\int_{S^2}\Omy\Tr(f\delta f) =\frac{10\sqrt{6\pi}}{3\sqrt5}\,\delta\phi_{20}.
    \label{eq:su3-phi-tadpole}
\end{align}
In Ref.~\cite{Iso:2021nas}, the condensation of symmetric Higgs modes does not induce linear terms for other KK scalar modes.
In contrast, the condensation of the $k=2$ harmonic mode induces a linear term for the physical scalar in our example. Thus, the configuration in Eq.~\eqref{eq:su3-h2-vev}, although a local minimum of the harmonic potential, is not a stationary point of the full scalar potential. A nonzero $\phi$ variation can lower its energy. The vacuum structure arising from the interplay between the harmonic modes and the physical scalar modes $\phi$ is an interesting subject for future studies.

\section{Summary and discussion}
\label{sec:summary}

In this paper, we have studied pure Yang--Mills theory
with a general gauge group on $M^4\times S^2$ in the
presence of a background gauge field.
Since the covariant exterior derivative associated with
the background is not nilpotent, we have constructed
an orthogonal, background-gauge-covariant Hodge-like
decomposition of the extra-dimensional gauge field.
With a suitable gauge-fixing term, we have diagonalized
the quadratic action and derived the KK mass spectra
of the four-dimensional fields.

The Hodge-like decomposition separates the extra-dimensional
gauge field into the NG modes $\chi$, the physical scalar
modes $\phi$, and the harmonic modes $h$.
While all the allowed modes of $\phi$ have positive mass
squared, the harmonic modes have negative mass squared.
For each root with positive integer charge $k \geq1$,
there exist $2k -1$ independent complex harmonic
modes with mass squared
\begin{align*}
    m_h^2=-\frac{k}{R^2}.
\end{align*}
The harmonic modes with $k=1$ correspond to the
scalar modes considered by Manton~\cite{Manton:1979kb}.
In addition to these modes, our decomposition captures tachyonic degrees of freedom with higher charges.
We have derived a general expression for the 
potential of the harmonic modes, including the interactions
involving these higher-charge modes, in terms of root inner
products, structure constants, and beta functions.

As concrete examples, we have investigated the condensation
of the harmonic modes for two different background fields
in $SU(3)$ gauge theory.
In Case~I, where the background breaks $SU(3)$ to
$SU(2) \times U(1)$, we have reproduced the scalar
potential obtained by Manton~\cite{Manton:1979kb}.
By reconstructing the gauge connection after the condensation,
we have shown that the condensation can be interpreted
as a change of the background field from $\mu$ to
$\mu_{\mathrm{res}}$.
The resulting configuration satisfies the six-dimensional
Yang--Mills equations and preserves the gauge symmetry
$SU(2)\times U(1)$, in which the $SU(2)$ subgroup
is different from that preserved by the original background.
This result is consistent with the symmetry restoration
discussed in Ref.~\cite{Iso:2021nas}.

In Case~II, where the background breaks $SU(3)$ to
$U(1)\times U(1)$, harmonic modes with $k=1$ and $k=2$
appear simultaneously.
We have found two types of minima of the harmonic potential.
At the global minimum, the condensation of the modes with
$k=1$ leads to a vanishing field strength and the full
restoration of the original $SU(3)$ gauge symmetry,
in agreement with Ref.~\cite{Iso:2021nas}.
On the other hand, the condensation of the modes with
$k=2$ gives a local minimum of the harmonic potential.
However, by explicitly evaluating the variation of the
potential along a physical scalar mode $\phi$, we have
shown that this configuration does not satisfy the
six-dimensional Yang--Mills equations.
This demonstrates that a minimum of the potential
restricted to the harmonic sector is not necessarily
a stationary point of the full scalar potential.

The importance of the higher-charge harmonic modes
becomes particularly clear when the background field
is chosen such that no harmonic mode with $k =1$ exists.
In such a case, the instability of the background is
entirely due to the harmonic modes with $k \geq2$.
Our framework provides a systematic way to investigate
the potential of these modes for different gauge groups
and background fields.

The present analysis also indicates the importance of
the interactions between the harmonic modes $h$ and
the physical scalar modes $\phi$ in understanding the
condensation of higher-charge modes.
The vacuum structure and the resulting gauge symmetry
arising from the interplay between these scalar modes
are interesting subjects for future studies.

\section*{Acknowledgments}
This work was in part supported by JST SPRING Japan Grant Number JPMJSP2178~(Y.H.).
This work was also partially supported by JSPS KAKENHI Grant Numbers JP23K13097~(K.A.), JP25KJ0401~(K.A.), JP25H01524~(J.S.), and JP26K21729~(J.S.).

\appendix

\section{\texorpdfstring{Useful identities for differential forms on $M^4\times S^2$}{Useful identities for differential forms on M4 x S2}}
\label{app:hodge-star}

We summarize the conventions and useful identities of differential forms
used in the main text. Throughout this appendix, we set $R=1$.

\subsection{Hodge star}
On an oriented $n$-dimensional manifold with metric $G_{MN}$,
the Hodge star acting on a $p$-form is defined by
\begin{equation}
    \star(\dd X^{M_1}\wedge\cdots\wedge\dd X^{M_p})
    \equiv\frac{\sqrt{|\det G|}}{(n-p)!}
    \varepsilon^{M_1\cdots M_p}{}_{N_{p+1}\cdots N_n}
    \dd X^{N_{p+1}}\wedge\cdots\wedge\dd X^{N_n},
    \label{eq:app-star-definition}
\end{equation}
where $\varepsilon$ is the completely antisymmetric symbol, equal to
$+1$ for the positively ordered coordinate indices, i.e., $\varepsilon_{0123}=1$ on $M^4$,
$\varepsilon_{\theta\varphi}=1$ on $S^2$, and
$\varepsilon_{0123\theta\varphi}=1$ on $M^4\times S^2$. Its upper
indices are raised with the inverse metric. For a $p$-form $u$,
\begin{align}
    \star^2 u=(-1)^{p(n-p)+s}u,
    \label{eq:app-star-square-general}
\end{align}
where $s$ is the number of negative eigenvalues of the metric.

We define $\star^{(x)}$ and $\star^{(y)}$ by applying
Eq.~\eqref{eq:app-star-definition} to the metrics $\eta_{\mu\nu}$
and $g_{ab}$ on $M^4$ and $S^2$, respectively.
For a $p$-form $\omega^{(x)}$ and a $q$-form $\eta^{(y)}$,
the six-dimensional Hodge star satisfies
\begin{align}
    \star(\omega^{(x)}\wedge\eta^{(y)})
    &=(-1)^{q(4-p)}(\star^{(x)}\omega^{(x)})
       \wedge(\star^{(y)}\eta^{(y)}).
    \label{eq:app-product-star}
\end{align}
The sign arises from interchanging forms of degrees $q$ and $4-p$.
With the metrics adopted in the main text, we have
\begin{align}
    (\star^{(x)})^2\omega^{(x)}&=(-1)^{1+p(4-p)}\omega^{(x)},
    & (\star^{(y)})^2\eta^{(y)}&=(-1)^{q(2-q)}\eta^{(y)},\\
    \star^{(x)}1&=\Omega^{(x)},
    &\star^{(y)}1&=\Omega^{(y)},\\
    \star^{(x)}\Omega^{(x)}&=-1,
    &\star^{(y)}\Omega^{(y)}&=1.
\end{align}
In particular, on $S^2$ with the negative-definite metric,
\begin{align}
    \star^{(y)}\dd\theta&=-\sin\theta\,\dd\varphi,
    \qquad
    \star^{(y)}\dd\varphi=\frac{1}{\sin\theta}\dd\theta,
    \qquad
    \star^{(y)}(\dd\theta\wedge\dd\varphi)
    =\frac{1}{\sin\theta}.
    \label{eq:app-star-components}
\end{align}
In particular, for one-forms $\omega$ and $\eta$ on $S^2$, it follows that
\begin{align}
    (\star^{(y)}\omega)\wedge(\star^{(y)}\eta)&=\omega\wedge\eta.
    \label{eq:app-star-wedge}
\end{align}
These identities also hold for matrix-valued forms, with the matrix
order unchanged.

\subsection{Covariant exterior derivative and its adjoint}
\label{app:adjoint}
For matrix-valued forms $\omega$ and $\eta$ of degrees $p$ and $q$,
respectively, the covariant exterior derivative satisfies the graded
Leibniz rule and the trace identity
\begin{align}
    \DD(\omega\wedge\eta)&=(\DD\omega)\wedge\eta
                  +(-1)^p\omega\wedge \DD\eta,
    \label{eq:app-D-Leibniz}\\
    \Tr(\DD\omega)&=\dd\Tr(\omega).
    \label{eq:app-D-trace}
\end{align}
The former follows from the graded commutator in the definition of $\DD$, Eq.~\eqref{eq:definition-D},
and the latter from the graded cyclicity of the trace.

On an $n$-dimensional manifold with $s$ negative metric eigenvalues,
the formal adjoint of the exterior derivative acting on an $r$-form is
$\dd^\dagger=(-1)^{n(r+1)+s+1}\star\dd\star$.
The same formula holds for $\DD^\dagger$ with $\dd$ replaced by $\DD$.
This follows by partial integration using the graded Leibniz rule,
the trace identity, and Eq.~\eqref{eq:app-star-square-general}.
On $M^4$ and $S^2$, the corresponding operators are
\begin{align}
    \dd^{(x)\dagger}=\star^{(x)}\dd^{(x)}\star^{(x)},
    \qquad
    \dd^{(y)\dagger}=-\star^{(y)}\dd^{(y)}\star^{(y)},
    \qquad
    \DD^{(y)\dagger}=-\star^{(y)}\DD^{(y)}\star^{(y)}.
    \label{eq:app-adjoint}
\end{align}
On the other hand, on $M^4\times S^2$ we define the adjoints
using the six-dimensional Hodge star:
\begin{align}
    \widehat{\dd^{(x)\dagger}}=\star\dd^{(x)}\star,
    \qquad
    \widehat{\dd^{(y)\dagger}}=\star\dd^{(y)}\star,
    \qquad
    \widehat{\DD^{(y)\dagger}}=\star \DD^{(y)}\star.
    \label{eq:app-six-dimensional-partial-adjoints}
\end{align}
Since $\DD=\dd^{(x)}+\DD^{(y)}$, we have
\begin{align}
    \dd^\dagger=\widehat{\dd^{(x)\dagger}}
                     +\widehat{\dd^{(y)\dagger}},
    \qquad
    \DD^\dagger=\widehat{\dd^{(x)\dagger}}
                     +\widehat{\DD^{(y)\dagger}}.
\end{align}
Here the hats distinguish the operators on the product spacetime, $M^4\times S^2$, 
from those on the factor spaces, $M^4$ and $S^2$.

\subsection{Action of the partial adjoints}

Using Eq.~\eqref{eq:app-product-star}, we can evaluate
the action of the partial adjoints on differential forms.
For example, for forms $\omega^{(x)}$ and $\eta^{(y)}$
with arbitrary dependence on both $x$ and $y$, we obtain
\begin{align}
    \widehat{\dd^{(x)\dagger}}\omega^{(x)}
    &=\dd^{(x)\dagger}\omega^{(x)},&
    \widehat{\dd^{(x)\dagger}}\eta^{(y)}
    &=0,\\
    \widehat{\DD^{(y)\dagger}}\omega^{(x)}
    &=0,&
    \widehat{\DD^{(y)\dagger}}\eta^{(y)}
    &=\DD^{(y)\dagger}\eta^{(y)}.
\end{align}
Similarly, we obtain the following identities useful
for deriving the quadratic action:
\begin{align}
    \widehat{\dd^{(x)\dagger}}
    \dd^{(x)}\eta^{(y)}
    &=-\Box\eta^{(y)},\\
    \widehat{\DD^{(y)\dagger}}
    \DD^{(y)}\omega^{(x)}
    &=-\hat{\bm J}^{2}\omega^{(x)},\\
    \widehat{\dd^{(x)\dagger}}
    \DD^{(y)}\omega^{(x)}
    &=-\DD^{(y)}
    \dd^{(x)\dagger}\omega^{(x)}.
\end{align}
Here, $\Box$ and $\hat{\bm J}^{2}$ act on the coefficients
of the differential forms.
In the last identity, we used the fact that
the background gauge field is independent of $x$.

\section{Details of mode functions}
\label{app:mode-functions}

\subsection{\texorpdfstring{Eigenfunctions of $\bm{J}^{(k)2}$}{Eigenfunctions of J(k)2}}
\label{app:scalar-mode-functions}
Following the calculation in our previous study~\cite{Asai:2025hdf},
we give the explicit form of the eigenfunctions $\mathcal{Y}_{kjm}$
of $\boldsymbol J^{(k)2}$. Since the eigenfunctions of $-i\partial_\varphi$
are proportional to $e^{im\varphi}$, we write
\begin{align}
    \mathcal{Y}_{kjm}(\theta,\varphi)
    = \Theta_{kjm}(\theta)\frac{e^{im\varphi}}{\sqrt{2\pi}}.
    \label{eq:app-mode-separation}
\end{align}
Substituting Eq.~\eqref{eq:app-mode-separation} into the eigenvalue
 equation of $\boldsymbol J^{(k)2}$, Eq.~\eqref{eq:Jk}, with
$\lambda_{kj}=j(j+1)-k^2$, and defining $z\equiv\cos\theta$, we obtain
\begin{align}
    \left[
        (1-z^2)\frac{\dd^2}{\dd z^2}-2z\frac{\dd}{\dd z}
        -\frac{m^2+k^2-2mkz}{1-z^2}+j(j+1)
    \right]\Theta_{kjm}=0.
    \label{eq:app-mode-ode}
\end{align}
The regular solutions at $z=1$ and $z=-1$ behave as
$(1-z)^{|m-k|/2}$ and $(1+z)^{|m+k|/2}$, respectively.
Thus, by changing the variable as
\begin{align}
    \Theta_{kjm}
    = (1-z)^{\frac{|m-k|}{2}}(1+z)^{\frac{|m+k|}{2}}w_{kjm},
    \label{eq:app-mode-substitution}
\end{align}
the differential equation for $w_{kjm}$ becomes
\begin{align}
    \bigg[ &(1-z^2)\frac{\dd^2}{\dd z^2}
    -\left\{(|m-k|+|m+k|+2)z+|m-k|-|m+k|\right\}
    \frac{\dd}{\dd z}
    \nonumber\\
    &+\left(j-\frac{|m-k|+|m+k|}{2}\right)
    \left(j+\frac{|m-k|+|m+k|}{2}+1\right)
    \bigg]w_{kjm}=0.
    \label{eq:app-mode-jacobi-ode}
\end{align}
This equation corresponds to the differential equation for the Jacobi
polynomials $P_n^{(a,b)}(z)$,
\begin{align}
    \left[(1-z^2)\frac{\dd^2}{\dd z^2}
        -\{(a+b+2)z+a-b\}\frac{\dd}{\dd z}
        +n(n+a+b+1)\right]P_n^{(a,b)}(z)=0,
\end{align}
where
\begin{align}
    a=|m-k|,\qquad b=|m+k|,\qquad
    n=j-\frac{|m-k|+|m+k|}{2}.
    \label{eq:app-jacobi-parameters}
\end{align}
For the regular solutions at both poles, $n$ is a non-negative integer.
Using $(|m-k|+|m+k|)/2=\max(|m|,|k|)$, we obtain
\begin{align}
    j=n+\max(|m|,|k|).
\end{align}
Since $j$ and $m$ are the quantum numbers of the $SU(2)$
algebra~\cite{Asai:2025hdf}, $m$ takes the values
$-j,-j+1,\ldots,j$.
The periodicity in $\varphi$ requires $m$ to be an integer,
and hence $j$ is also an integer.
For $m=0$, we have $j=n+|k|$, which implies that $k$
must be an integer.
Consequently, the allowed ranges of $j$ and $m$ are
\begin{align}
    j=|k|,|k|+1,\ldots,\qquad
    m=-j,-j+1,\ldots,j,
\end{align}
with $k\in\mathbb{Z}$.

Hence, the eigenfunctions are given by
\begin{align}
    \mathcal{Y}_{kjm}(\theta,\varphi)
    ={}&\frac{C_{kjm}}{\sqrt{2\pi}}e^{im\varphi}
    (1-z)^{\frac{|m-k|}{2}}(1+z)^{\frac{|m+k|}{2}}
    P_{n}^{(|m-k|,|m+k|)}(z),
    \qquad z=\cos\theta,
    \label{eq:app-mode-explicit}
\end{align}
where $C_{kjm}$ is the normalization factor
\begin{align}
    C_{kjm}
    =(-1)^{\frac{m+k+|m-k|}{2}}\sqrt{\frac{2j+1}{2^{|m-k|+|m+k|+1}}
    \frac{\Gamma\big(j- \frac{|m-k|+|m+k|}{2}+1\big)~\Gamma\big(j+ \frac{|m-k|+|m+k|}{2}+1\big)}{\Gamma\big(j- \frac{|m-k|-|m+k|}{2}+1\big)~\Gamma\big(j + \frac{|m-k|-|m+k|}{2}+1\big)}},
    \label{eq:app-mode-normalization}
\end{align}
so that
\begin{align}
    \int \dd\theta\,\dd\varphi\,\sin\theta\,
    \mathcal{Y}_{kjm}^*(\theta,\varphi)
    \mathcal{Y}_{kj'm'}(\theta,\varphi)=\delta_{jj'}\delta_{mm'}.
\end{align}
Our choice of the normalization factor gives
$\mathcal{Y}_{kjm}^*=(-1)^{m+k}\mathcal{Y}_{-k,j,-m}$. For $k=0$, the eigenfunctions reduce to the ordinary spherical harmonics
with this phase convention.

\subsection{Relation to the harmonic mode functions}
\label{app:harmonic-mode-functions}
We next show the relation between $\mathcal{Y}_{kjm}$ and the harmonic
mode functions $\mathcal{H}_{km}$, which describe the exceptional vector monopole harmonics~\cite{Weinberg:1993sg}. Recall that the latter are given by
\begin{align}
    \mathcal{H}_{km}(\theta,\varphi)
    =\frac{C_{km}}{\sqrt{2\pi}}e^{im\varphi}
    \left(\tan\frac{\theta}{2}\right)^{-m}(\sin\theta)^{k-1},
    \qquad
    C_{km}=\frac{(-1)^{k-1}}{\sqrt{2^{2k-1}B(k-m,k+m)}},
    \label{eq:app-harmonic-mode-function}
\end{align}
where $k\geq 1$ and $-k+1\leq m\leq k-1$.
Replacing the charge in Eq.~\eqref{eq:app-mode-explicit} by $k-1$
and setting $j=k-1$, we obtain
\begin{align}
    a=k-1-m,\qquad b=k-1+m,\qquad n=0.
\end{align}
Since $P_0^{(a,b)}(z)=1$, the corresponding eigenfunction is
\begin{align}
    \mathcal{Y}_{k-1,k-1,m}(\theta,\varphi)
    &=\frac{C_{k-1,k-1,m}}{\sqrt{2\pi}}e^{im\varphi}
    (1-\cos\theta)^{\frac{k-1-m}{2}}
    (1+\cos\theta)^{\frac{k-1+m}{2}}
    \nonumber\\
    &=\frac{C_{k-1,k-1,m}}{\sqrt{2\pi}}e^{im\varphi}
    \left(\tan\frac{\theta}{2}\right)^{-m}(\sin\theta)^{k-1}.
\end{align}
Furthermore, from Eq.~\eqref{eq:app-mode-normalization}, we find
\begin{align}
    C_{k-1,k-1,m}
    &=(-1)^{k-1}\sqrt{\frac{(2k-1)\Gamma(2k-1)}
        {2^{2k-1}\Gamma(k-m)\Gamma(k+m)}}
    \nonumber\\
    &=\frac{(-1)^{k-1}}{\sqrt{2^{2k-1}B(k-m,k+m)}}=C_{km}.
\end{align}
Thus, including the normalization factor, we obtain
\begin{align}
    \mathcal{H}_{km}(\theta,\varphi)
    =\mathcal{Y}_{k-1,k-1,m}(\theta,\varphi).
    \label{eq:app-harmonic-identity}
\end{align}
Note that this relation holds between the mode functions. The charge of
the root component of $h^+$ expanded in $\mathcal{H}_{km}$ is $k$,
whereas the first index of $\mathcal{Y}_{k-1,k-1,m}$ is $k-1$.

\clearpage
\bibliographystyle{utphys28mod}
\bibliography{ref}

\end{document}